\documentclass[USenglish,cleveref, autoref, thm-restate, algorithmic, algorithm]{lipics-v2021}

\title{On the Complexity of Partial Inverse Problems} 
\titlerunning{On the Complexity of Partial Inverse Problems}

\author{Christoph Grüne}{Faculty of Computer Science, RWTH Aachen University, Germany}{gruene@algo.rwth-aachen.de}{https://orcid.org/0000-0002-7789-8870}{}
\author{Dorothee Henke}{Business Decisions and Data Science, University of Passau, Germany}{dorothee.henke@uni-passau.de}{https://orcid.org/0000-0001-9190-642X}{}
\author{Berit Johannes}{MIT Sloan School of Management, Cambridge, MA}{berit@mit.edu}{}{}
\author{Eva Ley}{Institute for Mathematical Optimization, TU Braunschweig, Germany}{eva.ley@tu-braunschweig.de}{https://orcid.org/0009-0000-7927-4757}{}
\author{Maximilian Merkert}{Institute for Mathematical Optimization, TU Braunschweig, Germany}{m.merkert@tu-braunschweig.de}{https://orcid.org/0000-0002-7838-445X}{}
\author{James B. Orlin}{MIT Sloan School of Management, Cambridge, MA}{jorlin@mit.edu}{https://orcid.org/0000-0002-7488-094X}{}
\author{Lasse Wulf}{Department of Mathematics and Computer Science, University of Southern Denmark, Denmark}{lwulf@imada.sdu.dk}{https://orcid.org/0000-0001-7139-4092}{}

\nolinenumbers
\hideLIPIcs
\authorrunning{C. Grüne, D. Henke, B. Johannes, E. Ley, M. Merkert, J.B. Orlin, L. Wulf}



\usepackage{amsmath,amsfonts,amssymb}
\usepackage{todonotes}
\usepackage{color}
\usepackage{hyperref}
\usepackage[T1]{fontenc}
\usepackage[utf8]{inputenc}
\usepackage{graphicx}
\usepackage{xspace}

\usepackage{cleveref}
\crefname{claim}{claim}{claims}
\Crefname{claim}{Claim}{Claims}
\crefname{paragraph}{paragraph}{paragraphs}
\Crefname{paragraph}{Paragraph}{Paragraphs}

\DeclareMathOperator*{\argmax}{arg\,max}
\DeclareMathOperator*{\argmin}{arg\,min}
\DeclareMathOperator*{\sgn}{sgn}
\newcommand{\abs}[1]{\lvert #1 \rvert}
\newcommand{\norm}[1]{\lVert #1 \rVert}
\newcommand{\set}[1]{\left\{#1\right\}}

\newcommand{\subjectto}[0]{\text{s.t.}}
\newenvironment{mip}{\alignat{4}}{\endalignat}
\newcommand{\objective}[2]{#1 \quad & #2 \span}
\newcommand{\stconstraint}[4]{\subjectto \quad && #1 \quad & #2 \quad && #3 \qquad &&
\ifthenelse{\equal{#4}{}}{}{(\begin{array}{l} #4 \end{array})}}
\newcommand{\constraint}[4]{&& #1 \quad & #2 \quad && #3 \qquad &&
\ifthenelse{\equal{#4}{}}{}{(\begin{array}{l} #4 \end{array})}}

\newcommand{\requiredElements}{R}
\newcommand{\forbiddenElements}{F}

\newcommand{\universe}{{\cal U}}
\newcommand{\universeEmb}{{\cal U}_{\text{emb}}}

\newcommand{\solutionSet}{{\cal S}}
\newcommand{\solutionSetOpt}{{\cal S}_{\text{opt}}}
\newcommand{\instance}{I}   \newcommand{\instanceSet}{{\cal I}} \newcommand{\problem}{\Lambda}

\newcommand{\R}{\mathbb{R}}

\newcommand{\Z}{\mathbb{Z}}
\newcommand{\Q}{\mathbb{Q}}

\newcommand{\powerset}[1]{2^{#1}}

\newcommand{\fromto}[2]{\set{#1, \ldots, #2}}
\newcommand{\bin}[0]{\set{0,1}}

\newcommand{\Sp}[1]{\ensuremath{\Sigma^\PTIME_{#1}}\xspace}
\newcommand{\SigmaPtwo}{\ensuremath{\Sigma^\PTIME_2}\xspace}
\newcommand{\NP}{\textsf{NP}\xspace}
\newcommand{\coNP}{\textsf{coNP}\xspace}
\newcommand{\NPS}{\textsf{NP-S}\xspace}
\newcommand{\LOP}{\textsf{LOP}\xspace}

\newcommand{\PTIME}{\textsf{P}\xspace}

\newcommand{\leqSE}{\leq_{\mathrm{SE}}}
\newcommand{\leqTSE}{\leq_{\mathrm{TSE}}}

\newcommand{\U}{\mathcal{U}}
\newcommand{\F}{\mathcal{F}}
\newcommand{\sol}{\mathcal{S}}
\newcommand{\I}{\mathcal{I}}
\newcommand{\Uemb}{\U_{emb}}

\newcommand{\PIFthreshold}{\ensuremath{t_{\text{PI}}}\xspace}

\begin{document}

\maketitle

\begin{abstract}
    Partial inverse optimization problems are a class of bilevel optimization problems in which the leader aims to modify the follower's objective such that there is an optimal solution satisfying certain conditions. For combinatorial follower's problems, these usually require a solution to include certain elements from a discrete ground set while avoiding others. If the follower's problem is in \NP, we would naturally expect the corresponding partial inverse problem to be in~\SigmaPtwo, and if the follower's problem is \NP-complete, we would expect the partial inverse problem to be \SigmaPtwo-complete. However, this does not follow automatically; in particular, hardness so far has to be proven for each type of lower-level problem individually.
In this work, we give a meta-theorem showing that, for lower-level problems that are complete for the class \LOP of linear objective problems -- which includes a large number of classical \NP-hard combinatorial problems --, deciding feasibility of partial inverse problems given bounds for the modified objective weights is indeed \SigmaPtwo-complete, implying that also the $p$-norm optimization version is \SigmaPtwo-hard.
Moreover, we show containment in \SigmaPtwo for the decision versions of the $p$-norm optimization version for $p \in \{1,2, \infty\}$. \end{abstract}

\section{Introduction}
\label{sec:intro-inverse}

In a standard optimization problem with a linear objective, the goal is to find a minimum-cost feasible solution for a given cost vector~$d$ and a feasible set $\F$.
\emph{Inverse optimization} reverses this question.
Given a feasible solution~$S^0 \in \F$ and a nominal cost vector $d$, find a cost vector~$w$ such that $S^0$ is optimal, while keeping $w$ to be as close as possible to~$d$, typically with respect to some norm.

The motivation for inverse optimization arises in several contexts.
Suppose a decision-maker has chosen $S^0$.
If we believe the decision-maker is approximately optimizing some unknown cost function, then inverse optimization recovers a cost vector $w$ consistent with the observed choice.
Therefore, the initial vector $d$ encodes a baseline reference.
By minimizing $\|w - d\|$, we find the cost vector that rationalizes $S^0$ while deviating as little as possible from $d$.
In operations research and machine learning, model parameters often enter linearly into an objective function.  
Given observed optimal (or near-optimal) solutions, inverse optimization fits the parameters to the data.

Inverse optimization is usually studied without constraints on the cost vector $w$ other than its distance to $d$.
In this paper, the admissible cost vectors are instead described by componentwise bounds $\ell \le w \le u$.
Bounds of this kind are natural in many applications.
Costs often have physical or economic limits, such as non-negativity or regulated prices.
Furthermore, costs might be also estimates with known error margins, so that the true cost of an element is only known to lie in an interval and some costs may not be allowed to change at all, which corresponds to $\ell_e = u_e$.
Bounds also lead to a clean question that does not depend on a choice of norm: is there \emph{any} admissible cost vector for which the observed decision is optimal?
This feasibility question is the subject of this paper.

Inverse optimization inherits some of the tractability of the forward problem.
That is, for an optimization problem with a linear objective that can be solved in polynomial time, the inverse optimization problem with respect to $L_1$ and $L_\infty$ can also be solved in polynomial time, even when bounds are added \cite{DBLP:journals/ior/AhujaO01}.
The inverse optimization problem for a mixed-integer program with respect to a $p$-norm, $p \in [1, \infty]$, is \coNP-complete \cite{DBLP:journals/siamjo/BulutR21}.
Consequently, inverse optimization generally preserves the complexity level associated with the forward problem, though it might shift the problem from $\NP$ to $\coNP$.

In many applications, the complete solution~$S^0$ may not be observable.
Instead, one may observe only a subset of the elements.
For example, in a routing context, one may observe some of the links used by the decision-maker but not the complete path or, in a scheduling context, one may observe which jobs are assigned to a given machine but not the full schedule.
The \emph{partial inverse} problem asks for a cost vector $w$ within the prescribed bounds $\ell, u$, and \emph{some} optimal solution $S$ that includes \emph{required} elements $\requiredElements$ and excludes \emph{forbidden} elements~$\forbiddenElements$, i.e.,  $\requiredElements \subseteq S$ and $\forbiddenElements \cap S = \emptyset$.

An important special case is \emph{robust preprocessing}, in which a single element $e'$ is required and none is forbidden.
Here the bounds describe uncertain costs since the true cost of each element is only known to lie in the interval $[\ell_e, u_e]$.
The question is whether $e'$ can be part of an optimal solution for some realization of the costs.
If not, $e'$ can be removed from the problem before the true costs are known, which reduces the size of the problem that must be solved later~\cite{lai2003complexity,kasperski2016robust}. 

The extension from inverse optimization to partial inverse optimization, however, increases the computational difficulty.
Partial inverse optimization problems can be \NP-hard even when the forward problem is solvable in polynomial time \cite{DBLP:journals/rairo/Gassner10}.
Furthermore, by introducing bounds, even robust preprocessing instances for polynomial-time solvable forward problems can turn \NP-hard \cite{DBLP:journals/jgo/LeyM25}.
For a large class of \NP-hard forward problems, we show that deciding whether a partial inverse problem with bounds has a solution is complete for the second level  {\SigmaPtwo} of the polynomial hierarchy, one level above \NP.

\subsection{The problems we consider}
\label{sec:intro-lop}

Our results apply to a broad class of combinatorial optimization problems, which we call \emph{linear objective problems} ($\LOP$).
In each of them, an instance comes with a finite ground set, such as the vertices of a graph, its edges, a family of sets, or a set of items, and every feasible solution is a subset of the ground set, such as a vertex cover, a tour, or a packing of a knapsack.
The cost of a solution is the sum of the costs of its elements.
Furthermore, the required and forbidden elements are subsets of the ground set of elements.

Within the class $\LOP$, $\LOP$-complete problems are the hardest problems.
Informally, a linear objective problem~$\Lambda$ is $\LOP$-complete if there is a reduction $g$ from {\sc Satisfiability} to $\Lambda$ with the property: For each instance $I$ of {\sc Satisfiability}, the set of solutions of $I$ corresponds to the set of optimal solutions of the instance $g(I)$ of $\Lambda$.
This describes a stronger property than a typical \NP-completeness reduction. However, most classical \NP-completeness reductions satisfy it.
In other words, many well-known problems are $\LOP$-complete, including minimum weight vertex cover, maximum weight independent set, set cover, knapsack, Steiner tree, and the traveling salesman problem~\cite{DBLP:journals/corr/abs-2611-11375}.
For our purposes, the element-by-element correspondence in these reductions is the important point because this allows us to transfer statements about required and forbidden elements from {\sc Satisfiability} to every $\LOP$-complete problem.
\Cref{sec:framework} gives the formal definitions.

\subsection{Contributions}
\label{sec:intro-contributions}

We use the $\LOP$ framework to derive general complexity results for the partial inverse variant of $\NP$-complete combinatorial problems.
We start the analysis by defining the \emph{partial inverse feasibility problem} \textsc{Partial Inverse Feasibility}-$\Lambda$ for every linear objective problem $\Lambda$.
The question is the following:
Given an instance of $\Lambda$, bounds $\ell_e \le u_e$ on the cost of every element $e$ of the ground set, and sets $R$ and $F$ of required and forbidden elements, are there costs within the bounds and a solution that contains $R$, avoids $F$, and is optimal for these costs?
Our contributions are as follows.

\begin{description}
\item[Membership.] For $p \in \{1,2,\infty\}$ and every linear objective problem $\Lambda$, \textsc{$p$-Norm Partial Inverse}-$\Lambda$ lies in \SigmaPtwo.
Since the $p$-norm partial inverse problem is a generalization of the corresponding partial inverse feasibility problem and the robust preprocessing problem for any $p$, the same holds for them.
For the remaining $p \in \R_{\geq 1}\setminus\{1,2\}$, we prove that there at least exists a polynomial-time encodable vector that is arbitrarily close to the optimum.

\item[Satisfiability.] We start our hardness analysis with the canonical problem \textsc{Partial Inverse Feasibility-Satisfiability} and show that it is \SigmaPtwo-complete, even if the formula is satisfiable, a single element is required, no element is forbidden, and all bounds lie in $\set{0,1}$.

\item[Meta-theorem.] Our main result transfers this hardness to every $\LOP$-complete problem.
\begin{quote}
\emph{For every $\LOP$-complete problem $\Lambda$, \textsc{Partial Inverse Feasibility}-$\Lambda$ is \SigmaPtwo-hard. This holds even if a single element is required and no element is forbidden.}
\end{quote}
As a direct consequence, \textsc{$p$-Norm Partial Inverse}-$\Lambda$ is \SigmaPtwo-hard.
Furthermore, the same reduction shows that the robust preprocessing problem of $\Lambda$ is \SigmaPtwo-hard for every $\LOP$-complete problem~$\Lambda$.

\item[Consequences.] To show that the partial inverse feasibility problem of an optimization problem is \SigmaPtwo-complete, it therefore suffices to show that the optimization problem is $\LOP$-complete.
Together with the compendium of $\LOP$-complete problems in~\cite{DBLP:journals/corr/abs-2611-11375}, we obtain \SigmaPtwo-completeness for the partial inverse feasibility versions of, among others, minimum weight vertex cover, maximum weight independent set, maximum clique, minimum dominating set, minimum set cover, minimum hitting set, minimum feedback vertex and arc set, 3-dimensional matching, minimum Steiner tree, knapsack, the traveling salesman problem, Hamiltonian path and cycle, subset sum, and partition.
For problems whose feasibility version is \NP-complete, such a result was shown in an unpublished working paper by Johannes and Orlin~\cite{JohannesOrlin2013PI}.
We formalize this observation and extend the list of problems that fall under this category.
Furthermore, we identify new cases that are optimization problems whose feasibility version is easy, such as minimum weight vertex cover and knapsack, for which the hardness is a result from optimizing the objective under the feasibility constraints.
\end{description}

Note that \SigmaPtwo-hardness of a problem implies that standard mixed-integer linear programming (MILP) techniques are insufficient to tackle the problem.
If a \SigmaPtwo-hard problem would admit a compact MILP formulation that can be computed in polynomial time, this would imply $\SigmaPtwo = \NP$.
Then, the polynomial hierarchy would collapse to the first level, which is assumed to not be the case (similar to $\PTIME \neq \NP$).
Therefore, to solve such problems, new (bilevel) techniques need to be developed.

\subsection{Related work}
\label{sec:intro-related}

The related work relevant to this paper covers five areas, which fall into two groups.
On the one hand, we cover literature on the optimization-related concepts, inverse optimization, partial inverse optimization, and robust preprocessing.
On the other hand, we collect the literature on computational complexity that is relevant to this paper, focusing on the polynomial hierarchy and meta-theorems. 

\paragraph*{Inverse Optimization.}
Inverse problems arise whenever a decision is observed and believed to be optimal, but the parameters that produced it are known only approximately. 
Burton and Toint~\cite{DBLP:journals/mp/BurtonT92} brought this question to the attention of the mathematical programming community with their study of inverse shortest path problems motivated by seismic tomography. 
Ahuja and Orlin~\cite{DBLP:journals/ior/AhujaO01} developed a general framework based on linear programming duality and showed that, if the forward problem is solvable in polynomial time for every linear cost function, then the inverse problem is also solvable in polynomial time under the $L_1$ and $L_\infty$ norms. 
These results, together with those of Yang and Zhang~\cite{yang1999two}, extend to the model in which the admissible cost vectors are described by componentwise bounds~\cite{JohannesOrlin2013PI}. 
Bulut and Ralphs~\cite{DBLP:journals/siamjo/BulutR21} showed that the decision version of inverse mixed-integer linear optimization is \coNP-complete. 
Related results concern the inverse $\{0,1\}$-knapsack problem~\cite{DBLP:journals/disopt/RolandFS13} and inverse problems with integrality constraints on the new cost vector~\cite{ley2026integral}. 
For underlying MILPs, Schaefer~\cite{DBLP:journals/ol/Schaefer09} respectively Lamperski and Schaefer~\cite{DBLP:journals/orl/LamperskiS15} gave exponential-sized formulations for the inverse problems based on superadditive duality.
Wang~\cite{DBLP:journals/orl/Wang09} proposed a cutting plane algorithm to solve inverse MILPs, which has been improved by Bodur, Chan and Zhu~\cite{DBLP:journals/informs/BodurCZ22}.
Surveys on inverse optimization are given by Heuberger~\cite{DBLP:journals/jco/Heuberger04} for combinatorial problems and, more recently, by Chan, Mahmood, and Zhu~\cite{DBLP:journals/ior/ChanMZ25}.
Related problems where also the feasible region of the forward problem can be modified have been studied for LPs by Buchheim and Duer \cite{buchheim2025feasibility} and for integer programs by Engelhardt, Kurtz, Birbil and Ralphs \cite{DBLP:journals/corr/abs-2510-17624}.

\paragraph*{Partial Inverse Optimization.}
In \emph{partial inverse} problems, only part of a solution is observed or prescribed.
Having only partial knowledge increases the complexity.
Even when the forward problem is solvable in polynomial time, the partial inverse problem can be \NP-hard. 
Yang~\cite{DBLP:journals/rairo/Yang01} proved that the partial inverse assignment problem is \NP-hard when the changes of the cost coefficients are bounded. 
Gassner~\cite{DBLP:journals/rairo/Gassner10} proved that the unbounded partial inverse minimum cut problem under the $L_1$ norm is strongly \NP-hard. 
Lai and Orlin~\cite{lai2003complexity} showed that the \emph{preprocessing} special case, in which a single element is required, is already \NP-complete for several problems whose inverse versions are solvable in polynomial time. 
Polynomial-time algorithms are known for several other special cases, including the partial inverse assignment problem under the $L_1$ norm without bounds~\cite{DBLP:journals/orl/YangZ07}, partial inverse sorting problems~\cite{DBLP:journals/coap/YangZ07}, and the partial inverse minimum spanning tree problem when weight increases are forbidden~\cite{DBLP:journals/eor/CaiDYZ08}. 
More recently, Ley and Merkert~\cite{DBLP:journals/jgo/LeyM25} developed solution methods for partial inverse combinatorial optimization problems in which weights can only be increased.
Ley, Lykourinos, Merkert, and Tillmann~\cite{ley2025solving} studied the partial inverse knapsack problem, whose forward problem is itself \NP-hard.
For \NP-hard forward problems, the first completeness results at this level are due to Johannes~\cite{johannes2011new} and Johannes and Orlin~\cite{JohannesOrlin2013PI}. 
They formulated the partial inverse problem with componentwise integer bounds on the costs and observed that, for a fixed solution $S$, it suffices to consider the single cost vector that takes the lower bounds on $S$ and the upper bounds elsewhere. 
They proved that the preprocessing version of 3-satisfiability is \SigmaPtwo-complete. 
They then showed that \emph{solution-preserving} polynomial transformations between \NP-complete problems~\cite{johannes2011new} carry over to the corresponding preprocessing problems, which yields \SigmaPtwo-completeness for the preprocessing versions of vertex cover, 3-dimensional matching, Hamiltonian cycle, and many other problems. 
Apart from the thesis, these results appeared only in unpublished working papers, and they are not widely known.

\paragraph*{Robust preprocessing.}
\label{sec:intro-preprocessing}
Robust preprocessing problems are a special case of partial inverse feasibility problems with bounds where $e'$ is a single required element and there are no forbidden elements. 
For a combinatorial optimization problem, the \emph{preprocessing problem} asks for an element~$e'$ whether it can be part of some optimal solution. 
In \emph{robust preprocessing}, costs are uncertain: each true cost $w_e$ lies in an interval $[\ell_e, u_e]$. 
The question is whether there exists a feasible solution containing $e'$ that is optimal for some cost vector in the uncertainty set. If not, $e'$ can be removed before the true costs are known.
Similarly, if every optimal solution must contain $e'$, it can be fixed in advance. 
In robust optimization, this question is studied as \emph{possible optimality} under interval uncertainty, see the survey of Kasperski and Zieli{\'n}ski~\cite{kasperski2016robust}.
Karasan, Pinar, and Yaman~\cite{karasan2003robust} observed that optimal solutions of the min-max regret shortest path problem use only possibly optimal arcs, so that all other arcs can be removed in a preprocessing step. 
Lai and Orlin~\cite{lai2003complexity} showed that the robust preprocessing problem for shortest path even in acyclic graphs, assignment and minimum cut are \NP-complete, while polynomial algorithms exist when feasible solutions form matroid bases, such as minimum spanning trees, or lattices, such as minimum-cost closures. 
Interval bounds of this kind were proposed by Lai and Sotskov~\cite{DBLP:journals/jors/LaiS99} and by Lai, Sotskov, Sotskova, and Werner~\cite{tsung1997optimal} for scheduling problems in which an estimate of the costs is available at some time $T$, but the actual costs become known only at a later time $T'$. Chanas and Zieli{\'n}ski~\cite{DBLP:journals/eor/ChanasZ02} studied the complexity of the closely related question of whether an activity in a network is possibly critical.
For \NP-hard problems, robust preprocessing problems can be harder: Johannes and Orlin~\cite{johannes2011new,JohannesOrlin2013PI} showed that the robust preprocessing problem is \SigmaPtwo-complete for 3-satisfiability and for problems such as vertex cover with a cardinality bound, 3-dimensional matching, and Hamiltonian cycle.

\paragraph*{The second level of the polynomial hierarchy.}
The polynomial hierarchy was introduced by Meyer and Stockmeyer~\cite{DBLP:conf/focs/MeyerS72,DBLP:journals/tcs/Stockmeyer76}, and the first complete problem for {\SigmaPtwo} is the $\exists\forall$-satisfiability problem as shown by Stockmeyer~\cite{DBLP:journals/tcs/Stockmeyer76} and Wrathall~\cite{DBLP:journals/tcs/Wrathall76}.
Introductions to the hierarchy can be found in the book of Papadimitriou~\cite{DBLP:books/daglib/0072413} and in the context of multilevel MILPs in the article of Jeroslow~\cite{DBLP:journals/mp/Jeroslow85}.
Schaefer and Umans~\cite{schaefer2002completeness} compiled a compendium of problems that are complete at the higher levels.
Woeginger~\cite{DBLP:journals/4or/Woeginger21} discussed the difficulties that a second quantifier introduces in optimization, and the report of a Dagstuhl seminar on optimization at the second level~\cite{DBLP:journals/dagstuhl-reports/BrotcorneBHH22} emphasizes that the methods developed for \NP-complete problems do not directly carry over to bilevel and robust optimization.
Surveys of bilevel optimization are given by Dempe and Zemkoho~\cite{dempe2020bilevel} and, for mixed-integer techniques, by Kleinert, Labb{\'e}, Ljubi\'c, and Schmidt~\cite{DBLP:journals/ejco/KleinertLLS21}.
Note that inverse optimization problems are bilevel problems in which the follower solves the forward problem and the leader modifies the costs of the follower's objective.

\paragraph*{Meta-theorems and solution-based reductions.}
Rather than proving completeness separately for each problem, a recent line of work derives completeness for entire classes of problems from the structure of their \NP-completeness proofs.
Johannes~\cite{johannes2011new} 
showed that solution-preserving transformations between \NP-complete problems yield \SigmaPtwo-completeness for adversarial problems, preprocessing problems, cost denying set problems, defining set problems, and counterexamples to \NP-conjectures.
Gr{\"u}ne and Wulf~\cite{DBLP:conf/ipco/GruneW25} developed meta-theorems establishing \SigmaPtwo- and \Sp{3}-completeness for broad classes of bilevel and robust optimization problems.
The same approach has been applied to recoverable robust optimization~\cite{DBLP:conf/mfcs/GruneW25}, to minimum cardinality interdiction problems~\cite{DBLP:journals/tcs/GruneW26}, and to Stackelberg pricing games~\cite{DBLP:conf/esa/GruneHRW26}.
Gr{\"u}ne, Johannes, Orlin, and Wulf~\cite{DBLP:journals/corr/abs-2602-12350} formalized the underlying solution structure in the class {\NP} with solutions (\textsf{NP-S}) and introduced solution-embedding reductions, and Gr{\"u}ne and Pfaue~\cite{DBLP:journals/corr/abs-2511-04308} collected many such reductions in a compendium.
The framework of linear objective problems~\cite{DBLP:journals/corr/abs-2611-11375}, on which this paper is based, extends \textsf{NP-S} to problems with a linear objective and preserves optimal solutions via tight solution-embedding reductions.

\section{Preliminaries}
\label{sec:preliminaries}

A \emph{language} is a set $L\subseteq \{0,1\}^*$.
For a language $L$, $w$ is a yes-instance if $w \in L$; otherwise it is a no-instance.
A language $L$ is contained in $\SigmaPtwo$ if and only if there exists some polynomial-time computable function $V$ (also called \emph{verifier}) such that, for all $w \in \set{0,1}^*$, there exist $m_1,m_2 = |w|^{O(1)}$,
$$
    w \in L \ \Leftrightarrow \ \exists y_1 \in \set{0,1}^{m_1} \ \forall y_2 \in \set{0,1}^{m_2}: V(w,y_1,y_2) = 1.
$$
An introduction to the polynomial hierarchy and the class {\SigmaPtwo} can be found in the book by Papadimitriou \cite{DBLP:books/daglib/0072413}.

A \emph{many-one-reduction} or \emph{Karp-reduction} from a language~$L$ to a language~$L'$ is a map $f : \{0,1\}^* \to \{0,1\}^*$ such that $w \in L$ if and only if $f(w) \in L'$ for all $w \in \{0,1\}^*$. 
A language~$L$ is \SigmaPtwo-hard if every $L' \in \Sigma^\PTIME_2$ can be reduced to $L$ with a polynomial-time many-one reduction.
If $L$ is both \SigmaPtwo-hard and contained in \SigmaPtwo, it is \SigmaPtwo-complete.

A \emph{Boolean variable} $x$ is a variable that takes one of the values 0 or 1.
Let $X = \fromto{x_1}{x_n}$ be a set of variables.
The corresponding \emph{literal set} is given by $L = \fromto{x_1}{x_n} \cup \fromto{\overline x_1}{\overline x_n}$.
A \emph{clause} is a disjunction of literals. 
A Boolean formula is in \emph{conjunctive normal form} (CNF) if it is a conjunction of clauses.
It is in \emph{disjunctive normal form} (DNF), if it is a disjunction of product terms, i.e. a conjunction of literals.
We use the convention that a clause may be represented by a subset of the literals, and a CNF formula (resp. DNF formula)~$\varphi$ may be represented by a set of clauses (resp. product terms).
For example, the set $\set{\set{x_1, \overline x_2},\set{x_2, x_3}}$ corresponds to the formula $(x_1 \lor \overline x_2)\land (x_2 \lor x_3)$.
We write $\varphi(X)$ to indicate that formula~$\varphi$ depends only on $X$.
Sometimes we are interested in cases where the variables are partitioned.
We indicate this case by writing $\varphi(X,Y,\ldots)$.

An \emph{assignment} of variables is a map $\alpha : X \to \bin$.
The evaluation of the formula $\varphi$ under assignment $\alpha$ is denoted by $\varphi(\alpha) \in \bin$.
We also denote a partial assignment $\alpha$ on $X$ of a formula with partitioned variables $\varphi(X, Y)$ with $\varphi(\alpha, Y)$.
We write $\alpha \vDash \varphi$ if $\alpha$ satisfies formula $\varphi$; that is, $\varphi(\alpha)=1$.
Assignments correspond to sets of literals.
For an assignment $\alpha$, we define
$$
    L_\alpha := \set{x_i : \alpha(x_i) = 1} \cup \set{\overline x_i : \alpha(x_i) = 0}.
$$
A clause $c \subseteq L$ is satisfied by $\alpha$ if $L_\alpha \cap c \neq \emptyset$.
Accordingly, we define the solution set of a CNF formula $\varphi$ with clause set $C$ by
$$
    \sol(\varphi) := \set{S \subseteq L : |S \cap \{x_i,\overline x_i\}| = 1~\forall i \in \{1,\ldots,n\}, |S \cap c| \geq 1~\forall c \in C}.
$$
Therefore, $S \in \sol(\varphi)$ if and only if $S = L_\alpha$ for some assignment with $\alpha \vDash \varphi$.

For a finite set $A$, we denote its power set by $2^A$.
A weight function on a set $A$ is a mapping  $d : A \to \R$.
For each subset $A' \subseteq A$, we define the weight of the subset $A'$ as $d(A') := \sum_{a \in A'} d(a)$.
For a map $f : A \to B$ and some subset $A' \subseteq A$, we define the image of the subset $A'$ as $f(A') = \set{f(a) : a \in A'}$. For some $B' \subseteq B$, we denote its preimage by $f^{-1}(B') = \set{a \in A : f(a) \in B'}$.
In this paper, it will be apparent whether a function is a cost function or not, and so the meaning of the notation will be clear from context.
For a weight function $d$ and a family $\F \subseteq 2^A$, we use the convention that $\arg\min_{F \in \F} d(F)$ and $\arg\max_{F \in \F} d(F)$ denote the sets of all minimizers and maximizers, respectively.

\section{Framework}
\label{sec:framework}

In this section, we recall the framework of $\NP$ with solutions ($\NPS$) and of linear objective problems ($\LOP$), which was developed in~\cite{DBLP:journals/corr/abs-2602-12350} and~\cite{DBLP:journals/corr/abs-2611-11375}.
We keep the presentation short and refer to these papers for proofs and further examples.
The framework serves two purposes in this paper.
First, it describes the lower level of a partial inverse problem as an optimization problem whose feasible solutions are subsets of an explicitly given universe.
This is what allows us to speak of required and forbidden elements.
Second, it provides reductions that map optimal solutions of one problem to optimal solutions of another, element by element.
This is what allows us to transfer the hardness of the partial inverse problem from \textsc{Satisfiability} to every $\LOP$-complete problem.
Throughout this section, we use \textsc{Dominating Set} as a running example.

\subsection{{\NP} with solutions}
\label{sec:nps}

In the standard definition of $\NP$, a problem is a language, that is, a set of yes-instances, and a polynomial-time verifier checks whether a proposed certificate proves that an instance is a yes-instance.
For many combinatorial problems, a certificate is a natural object, such as a satisfying assignment, a vertex cover, or a Hamiltonian cycle, and it is the structure of these objects that matters in multilevel optimization.
The class $\NPS$ makes this structure explicit:
every instance is associated with a universe of solution elements, and every solution is a subset of this universe.
$\NPS$ does not change the underlying yes/no question of an $\NP$ problem but it enriches its description by making explicit which elements a solution consists of.

\begin{definition}[Non-deterministic Polynomial Time with Solutions, {\cite[Definition~2]{DBLP:journals/corr/abs-2602-12350}}]
\label[definition]{def:nps}
A problem $\Pi = (\I, \U, \sol)$ is in $\NPS$ if there is a deterministic polynomial time Turing machine~$V$, such that
\begin{itemize}
    \item $\I \subseteq \set{0,1}^*$ is a language. We call $\I$ the set of instances of $\Pi$. 
    \item To each instance $I \in \I$, there is some set $\U(I)$, such that $|\U(I)| = |I|^{O(1)}$, where $|I|$ denotes the length of the input string.  We refer to $\U(I)$ as the universe associated to the instance $I$. 
    \item To each instance $I \in \I$, there is some (potentially empty) set $\sol(I) \subseteq \powerset{\U(I)}$ that we call the solution set associated to the instance $I$.
    \item For each $C \subseteq \U(I)$, $V(I, C) = 1$ if and only if $C \in \sol(I)$.
\end{itemize}
The decision question associated with an $\NPS$ problem is therefore: Is $\sol(I) \neq \emptyset$?
\end{definition}

As an example, we express \textsc{Satisfiability} as an $\NPS$ problem.
\medskip
\begin{description}
    \item[] \textsc{Satisfiability (Literal Universe)} as $\NPS$ problem \hfill\\
    \textbf{Instances $\I$:} \quad Literals $L = \fromto{\ell_1, \overline \ell_1}{\ell_n, \overline \ell_n}$, Clauses $C \subseteq 2^L$.\\
    \textbf{Universe $\U$:} \quad Literal set $L = \fromto{\ell_1, \overline \ell_1}{\ell_n, \overline \ell_n}$.\\
    \textbf{Solutions $\sol$:} \quad The solution set $\sol(\varphi)$, where $\varphi$ is defined by $L$ and $C$.
\end{description}

Every problem in $\NPS$ can be transformed into a language in $\NP$ by encoding the verifier into the instance~\cite[Lemma~3]{DBLP:journals/corr/abs-2602-12350}.
Thus $\NPS$ is not a larger complexity class than $\NP$, but a richer representation of $\NP$ problems.
In particular, two $\NPS$ problems with the same set of yes-instances are different if their universes or solution sets differ.

\paragraph*{Solution-embedding reductions.}
An ordinary many-one reduction preserves only the existence of solutions.
For multilevel problems, we need reductions that also preserve the correspondence between individual solution elements.
We illustrate this with a reduction from \textsc{Satisfiability} (with the literal set as universe) to \textsc{Dominating Set}.

\begin{example}[From \textsc{Satisfiability} to \textsc{Dominating Set}]
\label[example]{ex:sat-ds}
    We first consider the latter as $\NPS$ problem.
    Let $G=(V,E)$ be a graph.
    A set $D \subseteq V$ is \emph{dominating} if every vertex of $G$ is in $D$ or has a neighbor in $D$.
\medskip
\begin{description}
        \item[] \textsc{Dominating Set (Vertex Universe)} as $\NPS$ problem \hfill\\
        \textbf{Instances $\I$:} \quad A graph $G = (V,E)$ with vertices $V$ and edges $E$ and a threshold $k \in \Z$.\\
        \textbf{Universe $\U$:} \quad Vertices $V$.\\
        \textbf{Solutions $\sol$:} \quad All dominating sets of size at most $k$.
    \end{description}

    Let $\varphi$ be a CNF formula with variables $x_1, \ldots, x_n$, literal set $L$, and clauses $C_1, \ldots, C_m$.
    We construct a graph $G$ as follows.
    For each variable $x_i$, we introduce two \emph{literal vertices} $v_{x_i}$ and $v_{\overline{x}_i}$, joined by an edge, and two further vertices $a_i$ and $b_i$, each adjacent to both literal vertices.
    For each clause $C_j$, we introduce a vertex $c_j$, adjacent to $v_\ell$ for every literal $\ell \in C_j$.
    We set $k = n$ and define $f(\ell) = v_\ell$ for every $\ell \in L$.
    
    Let $D$ be a dominating set with at most $n$ vertices.
    The vertex $a_i$ is dominated only by $a_i$, $v_{x_i}$, or $v_{\overline{x}_i}$, and the same holds for $b_i$.
    Since these sets are disjoint for different $i$, and since $a_i$ does not dominate $b_i$, the set $D$ contains at least one of $v_{x_i}$ and $v_{\overline{x}_i}$ for every $i$.
    Hence, $D$ consists of exactly one literal vertex per variable and of nothing else, so $D = f(S)$ for a set $S \subseteq L$ that contains exactly one literal of each complementary pair.
    Since every clause vertex $c_j$ is dominated, $S$ satisfies every clause.
    Conversely, if $S \in \sol(\varphi)$ is the literal set of a satisfying assignment, then $f(S)$ is a dominating set with $n$ vertices.
    Therefore,
    $$
        \{f(S) : S \in \sol(\varphi)\} = \sol(G, n).
    $$
    The reduction does not only preserve the existence of solutions.
    Every satisfying assignment can be read off from the corresponding dominating set, and vice versa, by looking at the literal vertices.
\end{example}

In this example, every vertex of a solution lies in the image of $f$.
In general, a reduction introduces auxiliary elements, and only the embedded part of a solution is required to correspond to a source solution.
This leads to the following definition.
Suppose that $\Pi = (\mathcal{I}, \U, \sol)$ and $\Pi' = (\mathcal{I}', \U', \sol')$ are problems in $\NPS$, and that $g$ is a reduction from $\Pi$ to $\Pi'$.
Let $I \in \mathcal{I}$ denote instances of $\Pi$ and let $f : \U(I) \to \U'(g(I))$ be a function.
We define the \emph{embedded universe} by $\Uemb'(I) := f(\U(I))$ and may write $\Uemb'$ if $I$ is clear from the context.
We say that $f$ is \emph{solution-embedding} if it satisfies the following three properties:
\begin{enumerate}
  \item The function $f$ is injective,
  \item $\forall S \in \sol(I)\ \exists S' \in \sol'(g(I)) : f(S) = S' \cap \U'_{\mathrm{emb}}$,
  \item $\forall S' \in \sol'(g(I)) : f^{-1}(S' \cap \U'_{\mathrm{emb}}) \in \sol(I)$.
\end{enumerate}
The following lemma is an immediate consequence of the definition.

\begin{lemma}[{\cite[Lemma~3]{DBLP:journals/corr/abs-2611-11375}}]
\label[lemma]{lem:se-set}
Let $f\colon \U(I) \to \U'(g(I))$ be injective, and let $\U'_{emb} = f(\U(I))$.
Then $f$ is solution-embedding if and only if
$$
    \set{f(S) : S \in \sol(I)}  =\{S' \cap \U'_{emb} : S' \in \sol'(g(I))\}.
$$
\end{lemma}

\begin{definition}[Solution-embedding Reduction, {\cite[Definition~4]{DBLP:journals/corr/abs-2602-12350}}]
\label[definition]{def:se}
    Let $\Pi = (\I,\U,\sol)$ and $\Pi' = (\I',\U',\sol')$ be two problems in $\NPS$.
    We say that there is a solution-embedding reduction from $\Pi$ to $\Pi'$, and write $\Pi \leqSE \Pi'$, if
    \begin{itemize}
        \item There exists a function $g : \{0,1\}^* \to \{0,1\}^*$ computable in polynomial time in the input size $|I|$, such that $\sol(I) \neq \emptyset$ iff $\sol'(g(I)) \neq \emptyset$.
        \item For all $I \in \I$, there exists a function $f_I$ uniformly computable in polynomial time in $|I|$ such that $f_I$ is a solution-embedding mapping from $\U(I)$ to $\U'(g(I))$.
    \end{itemize}
\end{definition}

The construction of \Cref{ex:sat-ds} is a solution-embedding reduction from \textsc{Satisfiability} to \textsc{Dominating Set}.
A problem $\Pi \in$ $\NPS$ is \emph{$\NPS$-complete} if $\Pi' \le_{SE} \Pi$ for every $\Pi' \in$ $\NPS$.
Grüne, Johannes, Orlin, and Wulf~\cite[Theorem~7]{DBLP:journals/corr/abs-2602-12350} showed that \textsc{Satisfiability} is $\NPS$-complete, adapting the proof of the Cook--Levin theorem, and that many classical \NP-complete problems are $\NPS$-complete as well~\cite[Theorem~46]{DBLP:journals/corr/abs-2602-12350}.
Since solution-embedding reductions are transitive~\cite[Lemma~8]{DBLP:journals/corr/abs-2602-12350}, Example~\ref{ex:sat-ds} shows that \textsc{Dominating Set} is $\NPS$-complete.

\subsection{Linear objective problems}
\label{sec:lop}

The class $\NPS$ captures feasibility.
In a partial inverse problem, however, the lower level does not select an arbitrary feasible solution; it selects an optimal one.
To capture this, we equip an $\NPS$ problem with a linear objective function over its universe.
For an $\NPS$ problem $\Pi = (\mathcal{I}_0, \U, \sol)$, we associate with each instance a weight function $d : \U(I) \to \mathbb{Z}_{\ge 0}$, and the weight of a set $S \subseteq \U(I)$ is $d(S) = \sum_{u \in S} d(u)$.
The feasible solutions remain those of $\Pi$ and the weights determine which of them are optimal.

\begin{definition}[Linear Objective Problem, {\cite[Definition~5]{DBLP:journals/corr/abs-2611-11375}}]
\label[definition]{def:lop-opt}
A \emph{linear objective problem}~($\LOP$) $\Lambda_{opt} = (\I, \U, \sol, d, \sigma)$ based on an $\NPS$ problem $\Pi = (\I_0, \U, \sol)$ consists of
    \begin{itemize}
        \item $\I \subseteq \{0,1\}^*$ is a language. We call $\I$ the set of instances of $\Lambda_{\textsc{opt}}$.
        Every instance $I \in \I$ is a tuple $I = (I_0, d)$ of an underlying instance $I_0 \in \I_0$ and a weight function $d^{(I)}: \U(I) \to \Z_{\geq0}$.
        \item To each instance $I \in \I$, we associate the universe $\U(I) = \U(I_0)$.
        \item To each instance $I \in \I$, we associate the solution set $\sol(I) = \sol(I_0)$.
        \item $\sigma \in \{\min, \max\}$ is the optimization sense.
    \end{itemize}

    The set $\sol$ refers to all feasible solutions of the $\LOP$ problem.
    We let $\sol_{opt}$ denote the set of optimal solutions, i.e. $\sol_{opt}(I) = \arg\sigma_{S \in \sol(I)} d^{(I)}(S)$.
    If $\sol(I)=\emptyset$, then $\sol_{opt}(I) = \emptyset$.
\end{definition}

We restrict the weights to non-negative integers, which is the natural setting for the classical problems we consider.
Furthermore, hardness for non-negative weights implies hardness for arbitrary integral weights.
As a consequence, however, a maximization problem cannot simply be turned into a minimization problem by negating its weights, and we use a duality notion based on complementation instead (see \Cref{par:duality} and \Cref{sec:maximization}). 

\begin{example}[Dominating set, continued]
\label[example]{ex:ds-lop}
We consider another $\NPS$ problem version of \textsc{Dominating Set} with the universe $\U(G) = V$, which we denote by \textsc{Feasible Dominating Set}.
In this problem, an instance is a graph $G$, and the solution set $\sol(G)$ consists of all dominating sets of $G$.
This problem is indeed easy:
$V$ itself is always a dominating set.
The well-known problem \textsc{Minimum Cardinality Dominating Set} is the $\LOP$ problem based on \textsc{Feasible Dominating Set} with $d \equiv 1$ and $\sigma = \min$.
Its feasible solutions are all dominating sets, and its optimal solutions are the dominating sets of minimum size.
Compare this with the $\NPS$ problem \textsc{Dominating Set} of Example~\ref{ex:sat-ds}.
There, the cardinality bound~$k$ is part of the feasibility condition:
a dominating set with $k+1$ vertices is not a solution at all.
In the $\LOP$ problem, every dominating set is feasible, and the objective function distinguishes between them.
This distinction is essential for partial inverse problems.
If the costs of the vertices are changed, the lower level of a partial inverse problem compares a candidate solution with all dominating sets, not only with those of size at most $k$.
\end{example}

\subsubsection{The complexity class \LOP}
\label{sec:classLOP}

To compare linear objective problems by reductions, we work with decision problems, as is usual in complexity theory.
For this purpose, we add a threshold to each instance.
We show hardness of partial inverse problems by reductions between such decision problems, and the resulting complexity class is denoted by $\LOP$.

\begin{definition}[Linear Objective Problem (Decision Version), {\cite[Definition~6]{DBLP:journals/corr/abs-2611-11375}}]
\label[definition]{def:lop-dec}
A problem $\Lambda_{dec} = (\I, \U, \sol, d, t, \sigma)$ is in $\LOP$ if there is an $\LOP$ optimization problem $\Lambda_{opt} = (\I_{opt}, \U, \sol, d, \sigma)$ based on some $\Pi = (\I_0, \U, \sol) \in \NPS$ such that
    \begin{itemize}
        \item every instance $I \in \I \subseteq \set{0,1}^*$ is a tuple $I = (I_0,d,t)$ of an instance $(I_0, d) \in \I_{opt}$ and a threshold $t^{(I)} \in \mathbb Z$, and
        \item the universe, the solution set, the weight function, and the optimal solutions of $I$ are those of the instance $(I_0, d)$ of $\Lambda_{opt}$.
    \end{itemize}
    The set $\sol$ refers to all feasible solutions of the linear objective problem.
    For a \emph{minimization $\LOP$} problem ($\sigma = \min$), we define the set of \emph{threshold-feasible} solutions by $\sol_t(I) = \{S \in \sol(I) : d^{(I)}(S) \leq t^{(I)}\}$.
    For a \emph{maximization $\LOP$} problem ($\sigma = \max$), $\sol_t(I) = \{S \in \sol(I) : d^{(I)}(S) \geq t^{(I)}\}$.
    The question associated with an instance $I$ is whether $\sol_t(I) \neq \emptyset$.
\end{definition}

In the following, we write $\sol_z(I)$, $z \in \Z$, for the threshold-feasible solutions of $I$ when its threshold $t^{(I)}$ is replaced by $z$, i.e. $\sol_z(I) = \{S \in \sol(I) : d^{(I)}(S) \leq z\}$ for $\sigma = \min$ and $\sol_z(I) = \{S \in \sol(I) : d^{(I)}(S) \geq z\}$ for $\sigma = \max$.
We permit thresholds to be negative in order to properly define duals (see \Cref{par:duality}).
Since a minimization instance with negative threshold is a trivial no-instance and a maximization instance with negative threshold is equivalent to the same instance with threshold $0$, this is harmless.

For example, the decision version of \textsc{Minimum Cardinality Dominating Set} asks, for a graph $G$ and a threshold $t$, whether $G$ has a dominating set with at most $t$ vertices.
Its threshold-feasible solutions $\sol_t(G)$ are exactly the solutions $\sol(G, t)$ of the $\NPS$ problem \textsc{Dominating Set}.

This observation holds in general.
Each problem $\Lambda$ in $\LOP$ can be transformed into a problem in $\NPS$ with the same instances and universes, whose solution sets are the threshold-feasible sets $\sol_t(I)$:
the verifier first checks whether $S \in \sol(I)$ and then evaluates $d^{(I)}(S)$ and compares it with $t^{(I)}$~\cite[Lemma~7]{DBLP:journals/corr/abs-2611-11375}.
Together with~\cite[Lemma~3]{DBLP:journals/corr/abs-2602-12350}, it follows that each problem in $\LOP$ can be transformed into a language in $\NP$.
The transformation to $\NPS$ preserves the threshold-feasible solutions, but it absorbs the objective and the threshold into the feasibility condition, so that the distinction between feasible and optimal solutions is lost.
The notions of tight thresholds and tight reductions below are designed to retain this distinction.

\paragraph*{$\LOP$-completeness.}
For an instance with a nonempty solution set, the threshold-feasible solutions coincide with the optimal solutions exactly when the threshold is chosen appropriately.

\begin{definition}[Tight Threshold, {\cite[Definition~9]{DBLP:journals/corr/abs-2611-11375}}]
\label[definition]{def:tight}
Let $\Lambda = (\I,\U,\sol,d,t,\sigma)$ be in $\LOP$.
    When $\sigma = \min$, the threshold $t^{(I)} =: t$ is \emph{tight} if $\sol_t(I) \neq \emptyset$ and $\sol_{t-1}(I) = \emptyset$.
    When $\sigma = \max$, it is tight if $\sol_t(I) \neq \emptyset$ and $\sol_{t+1}(I) = \emptyset$.
\end{definition}

We call an instance $I \in \I$ tight if its threshold $t^{(I)}$ is tight.
A no-instance is never tight.
Since all weights are integers, the optimal value is a tight threshold for every yes-instance.
More precisely, we have the following characterization.

\begin{lemma}[{\cite[Lemma~10]{DBLP:journals/corr/abs-2611-11375}}]
\label[lemma]{lem:tight}
Let $\Lambda = (\I,\U,\sol,d,t,\sigma)$ be in $\LOP$, let $I \in \I$ with $\sol(I) \neq \emptyset$.
    \begin{enumerate}
        \item When $\sigma = \min$, $t^{(I)}$ is tight if and only if $t^{(I)} = \min_{S \in \sol(I)} d^{(I)}(S)$
        \item When $\sigma = \max$, $t^{(I)}$ is tight if and only if $t^{(I)} = \max_{S \in \sol(I)} d^{(I)}(S)$
        \item If $t^{(I)}$ is tight, then $\sol_t(I) = \sol_{opt}(I)$
    \end{enumerate}
\end{lemma}

In \Cref{ex:sat-ds}, every dominating set of $G$ has at least $n$ vertices, where $n$ is the number of variables in $\varphi$.
Hence, if $\varphi$ is satisfiable, the threshold $t = n$ is tight for \textsc{Minimum Cardinality Dominating Set} on $G$, and the threshold-feasible solutions, which correspond to the satisfying assignments of $\varphi$, are exactly the minimum dominating sets.
A reduction with this property maps optimal solutions to optimal solutions.
This is formalized as follows.

\begin{definition}[Tight Solution-embedding Reduction, {\cite[Definition~11]{DBLP:journals/corr/abs-2611-11375}}]
\label[definition]{def:tse}\hfill\\
Let $\Lambda = (\I,\U,\sol,d,t,\sigma)$ and $\Lambda' = (\I',\U',\sol',d',t',\sigma')$ be two problems in $\LOP$.
    We say that there is a tight solution-embedding reduction from $\Lambda$ to $\Lambda'$, and write $\Lambda \leqTSE \Lambda'$, if
    \begin{description}
        \item[(1)] there exists a function $g : \{0,1\}^* \to \{0,1\}^*$ computable in polynomial time in the input size $|I|$, such that $\sol_t(I) \neq \emptyset$ iff $\sol'_{t'}(g(I)) \neq \emptyset$ for every $I \in \I$;
        \begin{description}
            \item[(a)] $g(I)$ is tight for every tight instance $I \in \I$;
        \end{description}
        \item[(2)] there exists a family of functions $f_I: \U(I) \to \U'(g(I))$, uniformly computable in time polynomial in $|I|$, such that
        \begin{description}
            \item[(a)] $f_I$ is injective for every $I \in \I$;
            \item[(b)] $f_I$ is solution-embedding for every $I \in \I$ that is tight.
        \end{description}
    \end{description}
\end{definition}

On a tight instance, threshold-feasible and optimal solutions coincide.
Hence the solution-embedding property of a tight reduction is a correspondence between optimal solutions.
Combining \Cref{def:tse} with \Cref{lem:se-set} yields the following lemma, which is the only property of tight reductions that we use in our hardness proofs.

\begin{lemma}[{\cite[Lemma~12]{DBLP:journals/corr/abs-2611-11375}}]
\label[lemma]{lem:tse-opt}
Let $\Lambda = (\I,\U,\sol,d,t,\sigma)$ and $\Lambda' = (\I',\U',\sol',d',t',\sigma')$ be two problems in $\LOP$.
    If there is a tight solution-embedding reduction $(g,f_I)$ from $\Lambda$ to $\Lambda'$,
    then for every tight instance $I \in \I$, with $\U'_{emb} = f_I(\U(I))$,
    $$
        \set{f_I(S): S \in \sol_{opt}(I)} = \set{S' \cap \U'_{emb} : S' \in \sol'_{opt}(g(I))}
    $$
    and
    $$
        \sol_{opt}(I) = \set{f_I^{-1}(S' \cap \U'_{emb}): S' \in \sol'_{opt}(g(I))}.
    $$
\end{lemma}

\begin{lemma}[{\cite[Lemma~13]{DBLP:journals/corr/abs-2611-11375}}]
\label[lemma]{lem:tse-trans}
Tight solution-embedding reductions are transitive.
\end{lemma}

A problem $\Lambda \in$ $\LOP$ is \emph{$\LOP$-complete} if $\Lambda' \le_{TSE} \Lambda$ for every $\Lambda' \in$ $\LOP$.
As for $\NPS$, \textsc{Satisfiability} is the canonical complete problem.

\begin{theorem}[Cook--Levin Theorem Adapted to $\LOP$, {\cite[Theorem~17]{DBLP:journals/corr/abs-2611-11375}}]
\label{thm:cook-levin-lop}
\textsc{Satisfiability} (with literal or variable universe) is $\LOP$-complete with respect to polynomial-time tight solution-embedding reductions, even if $d: \U(I) \to \{0\}$ and $t = 0$.
\end{theorem}

With zero weights and threshold $0$, every satisfying assignment is optimal, so every satisfiable instance is tight.
By \Cref{thm:cook-levin-lop} and \Cref{lem:tse-trans}, a problem $\Lambda \in$ $\LOP$ is $\LOP$-complete as soon as there is a tight solution-embedding reduction from \textsc{Satisfiability} with zero weights to $\Lambda$.
For instance, the construction of \Cref{ex:sat-ds}, together with unit weights and threshold $t = n$, is such a reduction, since every dominating set of $G$ has at least $n$ vertices.
Hence \textsc{Minimum Cardinality Dominating Set} is $\LOP$-complete.
Grüne, Orlin, and Wulf~\cite{DBLP:journals/corr/abs-2611-11375} give a compendium of $\LOP$-complete problems, including minimum weight vertex cover, maximum weight independent set, set cover, knapsack, and the traveling salesman problem.

\subsubsection{Duality.}
\label{par:duality}
To transfer our results from minimization to maximization problems, we use the duality notion described in~\cite[Section~7]{DBLP:journals/corr/abs-2611-11375}.
By~\cite[Definition~40]{DBLP:journals/corr/abs-2611-11375}, the dual of an $\LOP$ problem is defined as follows:
For an $\LOP$ problem $\Lambda$ with solution sets $\sol(I)$, the dual problem $\Lambda^D$ has the same instances, universes, and weights, the solution sets
$$
    \sol^D(I) = \{S \subseteq \U(I) : (\U(I) \setminus S) \in \sol(I)\},
$$
the opposite optimization sense, and the threshold $d(\U(I)) - t$.
We denote the corresponding dual instance of $I$ by $\delta(I)$.
Since $d(S) = d(\U(I)) - d(\U(I) \setminus S)$, complementation maps the optimal solutions of $\Lambda$ bijectively onto those of $\Lambda^D$.
Even though all weights are non-negative, $d(\U(I)) - t$ might be negative and this is the reason, why we allow negative thresholds.
For example, the dual of \textsc{Minimum Weight Vertex Cover} is \textsc{Maximum Weight Independent Set}.
The duality notion has several useful properties.
\begin{lemma}[{\cite[Lemma~41]{DBLP:journals/corr/abs-2611-11375}}]
\label[lemma]{Lemma-duality}
    Let $\Lambda = (\I,\U,\sol,d,t,\sigma) \in \LOP$ and let $I \in \I$, then the following holds
    \begin{enumerate}
        \item $\Lambda^D \in \LOP$ and $(\Lambda^D)^D = \Lambda$.
        \item $\mathcal{S}^D_{t^D}(\delta(I)) = \mathcal{S}_t(I)^D$;
            that is, the threshold-feasible solutions of $\delta(I)$ are exactly the complements of the threshold-feasible solutions of~$I$.
        \item If $\mathcal{S}(I) \neq \emptyset$, then $\mathcal{S}^D_{\mathrm{opt}}(\delta(I)) = \mathcal{S}_{\mathrm{opt}}(I)^D$.
        \item The threshold $t$ is tight for $I$ if and only if $t^D$ is tight for $\delta(I)$.
    \end{enumerate}    
\end{lemma}

Furthermore, we are able to transfer results from minimization $\LOP$ problems to maximization $\LOP$ problems because $\Lambda$ is $\LOP$-complete if and only if $\Lambda^D$ is $\LOP$-complete~\cite[Theorem~44]{DBLP:journals/corr/abs-2611-11375}.
More specifically by \cite[Corollary~45]{DBLP:journals/corr/abs-2611-11375}, for every $\LOP$-complete maximization problem $\Lambda$, the dual $\Lambda^D$ is an $\LOP$-complete minimization problem with the same weights.

 \section{Partial Inverse Problems}
\label{sec:partial-inverse-definition}

In this section, we introduce partial inverse optimization problems based on $\LOP$ problems.
For any $\LOP$ optimization problem $\Lambda$, a partial inverse optimization problem asks to modify the objective vector $d$, such that a solution that contains certain elements from a set of \emph{required elements} $\requiredElements$ and does not contain other elements from a set $\forbiddenElements$ of \emph{forbidden elements} becomes optimal for $\Lambda$. Note that this formulation uses the optimistic assumption, as we will do throughout this paper.
Within this bilevel setting, we consider the feasibility problem of whether an appropriate modified objective vector $w$ exists within given bounds, as well as the optimization problem asking for a modification of the input objective $d$ that is minimal w.r.t. some $p$-norm with $p \in \R_{\geq 1} \cup \{\infty\}$. The latter is the most commonly studied version in the literature, especially for $p=1$ and $p=\infty$, see Section~\ref{sec:intro-related}.

{We state the definitions for \emph{minimization} problems in $\LOP$, that is, for problems of the form $\Lambda=(\instanceSet, \universe, \sol, d, \min)$.
Maximization problems are treated in \Cref{rem:PI-max,rem:PIF-max}.}

\begin{definition}[The $p$-norm Partial Inverse Problem]
    Let a problem $\Lambda=(\instanceSet, \universe, \sol, d, {\min})$ in $\LOP$ be given.
    The partial inverse problem associated to $\Lambda$, denoted {\sc $p$-Norm Partial Inverse-$\Lambda$}, is defined as follows:
    The input is 
        an instance $\instance \in \instanceSet$ together with
a set of required elements $\requiredElements \subseteq \universe(\instance)$, 
        a set of forbidden elements $\forbiddenElements \subseteq \universe(\instance)$,
lower and upper bounds $\ell_e, u_e \in \mathbb{Q}_{\geq 0} \cup \set{\infty}$, with $\ell_e \le u_e$, for all $e \in \universe(\instance)$.
The task is to compute:
    \begin{mip}
        \objective{\min_{w,S}}{\norm{d^{(I)} - w}_p}\\
        \stconstraint{w}{\in}{[\ell, u]}{}\\
\constraint{\requiredElements}{\subseteq}{S}{}\\
        \constraint{S \cap \forbiddenElements}{=}{\emptyset}{}\\
        \constraint{S}{\in}{{\argmin_{S' \in \sol(\instance)}}\set{w(S')}.}{} \label{PI:argmin}
    \end{mip}
\end{definition}

In the following, we denote an instance of a partial inverse problem by the tuple $(\instance, {\requiredElements}, {\forbiddenElements}, {\ell}, {u})$. Even though $d$ is non-negative, we do not require the same for the bounds $\ell, u$ or the new weights $w$.
Note that the sets of required and forbidden elements $\requiredElements$ and $\forbiddenElements$ as well as the lower and upper bounds $\ell, u$ depend on the instance $I$.
However, we will not explicitly write down this dependence in order to simplify the notation.

\begin{remark}[Maximization problems]\label[remark]{rem:PI-max}
    For a maximization problem $\Lambda=(\instanceSet, \universe, \sol, d, \max)$ in $\LOP$, the problem {\sc $p$-Norm Partial Inverse-$\Lambda$} is defined in the same way, with $\argmin$ replaced by $\argmax$ in \eqref{PI:argmin}.
\end{remark}

For the decision version of {\sc $p$-Norm Partial Inverse-$\Lambda$}, a rational threshold \PIFthreshold is given as part of the input and an instance $(I,R,F,\ell,u,\PIFthreshold)$ is a yes-instance if and only if there exists a solution of the instance $(I,R,F,\ell,u)$ of {\sc $p$-Norm Partial Inverse-$\Lambda$} with $\norm{d^{(I)} - w}_p \leq \PIFthreshold$.

{The $p$-norm partial inverse problem has a feasible solution if and only if there are a weight function $w \in [\ell, u]$ and a solution $S$ that satisfy all of its constraints. This feasibility question does not depend on $p$ or on $d$, and it is the subject of this paper.}

\begin{definition}[The Partial Inverse Feasibility Problem]\label[definition]{def:PIF}
    Let a problem $\Lambda=(\instanceSet, \universe, \sol, d, \min)$ in $\LOP$ be given.
    The partial inverse feasibility problem associated to $\Lambda$, denoted {\sc Partial Inverse Feasibility-$\Lambda$}, is defined as follows:
    The input is 
        an instance $\instance \in \instanceSet$ together with
a set of required elements $\requiredElements \subseteq \universe(\instance)$, 
        a set of forbidden elements $\forbiddenElements \subseteq \universe(\instance)$,
lower and upper bounds $\ell_e, u_e \in \mathbb{Q}_{\geq 0} \cup \set{\infty}$, with $\ell_e \le u_e$, for all $e \in \universe(\instance)$.
The question is whether there is a weight function $w: \U(I) \to {\R}$ and a solution $S \subseteq \U(I)$ such that 
    \begin{mip}
\constraint{w}{\in}{[\ell, u]}{}\\
\constraint{\requiredElements}{\subseteq}{S}{}\\
        \constraint{S \cap \forbiddenElements}{=}{\emptyset}{}\\
        \constraint{S}{\in}{{\argmin_{S' \in \sol(\instance)}}\set{w(S')}.}{} \label{PIF:argmin}
    \end{mip}
\end{definition}

Again, we will denote an instance of a partial inverse feasibility problem by the tuple $(\instance, {\requiredElements}, {\forbiddenElements}, {\ell}, {u})$.

\begin{remark}[Maximization problems]\label[remark]{rem:PIF-max}
For a maximization problem $\Lambda=(\instanceSet, \universe, \sol, d, \max)$ in $\LOP$, the problem {\sc Partial Inverse Feasibility-$\Lambda$} is defined in the same way, with $\argmin$ replaced by $\argmax$ in \eqref{PIF:argmin}.
\end{remark}

\begin{remark}[The role of the bounds]\label[remark]{rem:PIF-bounds}
Without the bounds $\ell, u$, the problem {\sc Partial Inverse Feasibility-$\Lambda$} would be much simpler: for $w \equiv 0$, every solution is optimal, so the answer would be yes if and only if some $S \in \sol(\instance)$ satisfies $\requiredElements \subseteq S$ and $S \cap \forbiddenElements = \emptyset$. This is an ordinary $\NPS$ question about feasibility because it does not involve optimality. The bounds are what make {\sc Partial Inverse Feasibility-$\Lambda$} a question about optimal solutions of the underlying $\LOP$ problem.
\end{remark}

\subsection{Two special cases}
\label{sec:PIF-special-cases}

The above definition gives rise to the special cases of inverse feasibility and robust preprocessing problems.

\subparagraph*{Inverse feasibility.}
Inverse optimization feasibility is the special case of partial inverse optimization feasibility in which $\requiredElements \cup \forbiddenElements = \universe(\instance)$.
We assume, as usual, that $\requiredElements \cap \forbiddenElements = \emptyset$; otherwise, there cannot be a feasible solution.
In inverse optimization, the only candidate is $S = \requiredElements$, and the question is whether $\requiredElements \in \sol(\instance)$ and $\requiredElements$ is optimal for some $w \in [\ell, u]$.
Inverse optimization problems in the literature often impose no bounds on the weights~$w$~\cite{DBLP:journals/ior/AhujaO01,DBLP:journals/jco/Heuberger04}.
For such problems, the feasibility question is trivial and only the norm objective is of interest.

\subparagraph*{Robust preprocessing.}
Suppose that $\requiredElements = \set{e'}$ for a single element $e'$ and $\forbiddenElements = \emptyset$.
Then the question is whether $e'$ belongs to an optimal solution for some $w \in [\ell, u]$.
This is the robust preprocessing problem of Section~\ref{sec:intro-preprocessing}.
If the answer is no, then $e'$ can be deleted from the instance before the true weights are known.
Symmetrically, the case $\requiredElements = \emptyset$ and $\forbiddenElements = \set{e'}$ asks whether some optimal solution avoids $e'$; if not, $e'$ can be fixed in advance.
We therefore, denote these both versions as robust preprocessing problems.
We show that already the robust preprocessing problem of $\Lambda$ is \SigmaPtwo-complete for every $\LOP$-complete problem $\Lambda$.

\section{Containment}

In this section, we show the containment of different versions of partial inverse problems based on any problem in $\LOP$.
We first show that the $p$-norm partial inverse problem for $p \in \{1,2,\infty\}$ is in $\SigmaPtwo$, by utilizing tools from linear optimization for $p \in \{1,\infty\}$ and from quadratic optimization for $p = 2$.
For any other number $p \in \R_{\geq 1} \setminus \{1,2\}$, however, these arguments are not directly extendable.
We discuss this shortly and then proceed to show that, nevertheless, there is a solution that is $\varepsilon$ close to the optimal solution.
Since $p$-norm partial inverse problems are a generalization of partial inverse feasibility problems and robust preprocessing problems, the results can easily be applied to these as well.

\begin{theorem}\label{thm:containment:p12infty}
    For all $\Lambda$ in $\LOP$, the decision version of {\sc $p$-Norm Partial Inverse-$\Lambda$} is in {\SigmaPtwo} for $p \in \{1,2,\infty\}$.
\end{theorem}
\begin{proof}
Let an instance $(I,R,F,\ell,u,t)$ of the decision version of {\sc $p$-Norm Partial Inverse-$\Lambda$} be given.
We must decide whether there exist $w$ and $x^* \in \sol(I)$ such that
\[
    \|d-w\|_p \leq t, \qquad
    \ell \leq w \leq u, \qquad
    \forall i \in R, x^*_i = 1, \qquad
    \forall i \in F, x^*_i = 0 
\]
and
\[
    w^\top x^* \leq w^\top x
    \qquad \text{for all } x \in \sol(I),
\]
where $x^*$ and $x$ denote the characteristic vectors of subsets of $\sol(I)$.
Since $w$ and $x^*$ are both existentially quantified, we may first guess $w$ and $x^*$.
We then check if $x^* \in \sol(I)$, $x^*_i = 1$, $\forall i \in R$, and $x^*_i = 0$, $\forall i \in F$.
We also check if $\|d-w\|_p \leq t$ and $\ell \leq w \leq u$.
At last, we verify optimality of $x^*$ by a universal check over all solutions in $\sol(I)$.
Thus, it remains only to show that whenever such a witness exists, there is one of polynomial bit-complexity.
For a fixed $x^*$, define \[
    P_{x^*} :=
    \left\{
        w \in \mathbb{R}^{\U(I)} :
        \ell \leq w \leq u,\;
        w^\top x^* \leq w^\top x
        \quad \forall x \in \sol(I)
    \right\}.
\]

For $p \in \{1,\infty\}$, the constraint $\|d-w\|_p \leq t$ can be written as a system of linear inequalities by adding at most a linear number of auxiliary variables, so the feasible region becomes a rational polyhedron.
Observe that the number of constraints might be exponential.
However, we shortly argue that a solution, provided it exists, is still polynomially encodable.
If $\{w : w \in P_{x^*}, \|d-w\|_p \leq t\}$ is nonempty, then by standard LP arguments, there is a point that can be described by $O(|\U(I)|)$ many constraints.
Note that every constraint is of polynomial encoding complexity in the input.
Utilizing Cramer's rule, we are able to show that there is a point that has polynomial encoding complexity.
Hence, in these cases a polynomial-size witness exists.

For $p=2$, fix $x^*$ and consider the problem: $ \min\{\|d-w\|_2^2 : w \in P_{x^*}\}$.
Note that the original objective $\|d-w\|_2$ is squared and that a minimum corresponding to the objective function $\|d-w\|_2$ is the same as the minimum corresponding to $\|d-w\|_2^2$.
If $P_{x^*}$ is nonempty, this problem has a unique optimal solution $w^*$ because (i) the objective function is strictly convex, (ii) the optimum
objective value is bounded from below by 0, and (iii) the feasible region is convex and closed.

Since for convex problems the KKT conditions are necessary and sufficient for global optimality if a constraint qualification holds (which is always the case for polyhedral descriptions of the feasible region), $w^*$ is also the only (primal part of a) KKT point of the problem.

Let $Aw=b$ be a maximal linearly independent subsystem of the constraints for which $w^*$ is tight.
Then $w^*$ together with a vector $\lambda^*$ of KKT multipliers is uniquely determined by the nonsingular linear system
\[
\begin{pmatrix}
2I & A^\top\\
A & 0
\end{pmatrix}
\begin{pmatrix}
w\\
\lambda
\end{pmatrix}
=
\begin{pmatrix}
2d\\
b
\end{pmatrix}
\]
consisting of the stationarity condition and $Aw=b$. Invertibility of the constraint matrix follows from the invertibility of its upper left block together with invertibility of the Schur complement $0 - A(2I)^{-1}A^\top = -\frac{1}{2}AA^\top$.
Since the system has polynomial size and all coefficients have polynomial bit-complexity, Cramer's rule implies that also $w^*$ has polynomial bit-complexity.

Therefore, in all three cases $p \in \{1,2,\infty\}$, a yes-instance has a polynomial-size certificate $(w,x^*)$, and the certificate can be verified in polynomial time with one existential and one universal quantifier.
Hence, the decision version of {\sc $p$-Norm Partial Inverse-$\Lambda$} lies in \SigmaPtwo.

At last, consider {\sc $p$-Norm Partial Inverse-$\Lambda$} for $\LOP$ maximization problems $\Lambda$.
As described in \Cref{rem:PI-max}, the $\argmin$ in \eqref{PI:argmin} is changed to an $\argmax$.
Therefore, the constraint
$$
    w^\top x^* \leq w^\top x \quad \text{for all } x \in \sol(I)
$$
defining $P_{x^*}$ is changed to 
$$
    w^\top x^* \geq w^\top x \quad \text{for all } x \in \sol(I).
$$
Therefore, the argument is completely analogous for the maximization case.
\end{proof}

\begin{corollary}
    \label[corollary]{cor:PIFcontainment}
    For all $\Lambda$ in $\LOP$, {\sc Partial Inverse Feasibility-$\Lambda$} is in \SigmaPtwo.
\end{corollary}
\begin{proof}
    If {\sc Partial Inverse Feasibility-$\Lambda$} is a yes-instance, we may use the vector $w$ and the solution $x^*$ from \Cref{thm:containment:p12infty} as certificate.
    Note that the constraint $\|d-w\|_p \leq t$ can be dropped in this case.
    For the maximization case, again the $\argmin$ in \eqref{PIF:argmin} is changed to $\argmax$.
    The rest is analogous.
\end{proof}

\subsection{The approximate partial inverse problem}

We have analyzed the cases of $p$-norms, where $p \in \{1,2,\infty\}$.
For general $p \in \R_{\geq 1} \setminus \{1,2\}$, it is not easily possible to show containment in \SigmaPtwo.
The reason is that by the KKT-conditions, an optimal vector $w^*$ has to fulfill the stationarity condition
$$
    \nabla \norm{w}_p = - A^\top \mu^*, \text{ for some } \mu^* \geq 0,
$$
where
$$
    \nabla \norm{w}_p = \frac{1}{\norm{w}^{p-1}_p} \left(\sgn(w_1)|w_1|^{p-1}, \ldots, \sgn(w_n)|w_n|^{p-1}\right)^\top.
$$
This introduces fractional exponents into the solution.
Even under the assumption that the constraint matrix $A$ and the dual variables $\mu^*$ are rational, the optimal vector $w^*$ will generally include radical expressions.
Consequently, the exact minimum-norm vector cannot be represented in general as a rational vector of polynomial bit-complexity.
This property introduces a fundamental barrier to show the containment in {\SigmaPtwo} for the decision variant, where we exactly ask a threshold to be fulfilled, i.e. $\norm{d-w}_p \leq \PIFthreshold$.

To mitigate these encoding issues, we shift our focus from finding an exact (possibly irrational) optimal vector $w^*$ to finding a rational vector that is arbitrarily close to it.
We therefore introduce the following $\varepsilon$-approximate version of the partial inverse problem.

\begin{definition}[The $\varepsilon$-approximate $p$-norm Partial Inverse Problem]
    Let a problem $\Lambda=(\instanceSet, \universe, \sol, d, \sigma)$ in $\LOP$ be given.
    The approximate partial inverse problem associated to $\Lambda$, denoted {\sc Approximate $p$-Norm Partial Inverse-$\Lambda$}, is defined as follows:
    The input is 
        an instance $\instance \in \instanceSet$ together with
a set of required elements $\requiredElements \subseteq \universe(\instance)$, 
        a set of forbidden elements $\forbiddenElements \subseteq \universe(\instance)$,
lower and upper bounds $\ell_e, u_e \in \mathbb{Q}_{\geq 0} \cup \set{\infty}$, with $\ell_e \le u_e$, for all $e \in \universe(\instance)$,
and an approximation value $\varepsilon \in \Q$.
We define
    $$
        W = \set{ w : w \in [l, u], \ R \subseteq S, \ S \cap F = \emptyset \ \text{for some } S \in \arg\sigma_{S' \in \sol(\I)}\set{w^\top S'}}
    $$
    The task is to find a $w \in W$ for some $w^* \in \argmin_{w \in W} \norm{d-w}_p$
such that $\norm{w^* - w}_1 \leq \varepsilon$.
\end{definition}

We can now prove that there is a weight vector $w$ that can be chosen arbitrarily close to the optimum vector under any $p$-norm with $p \in \R_{\geq 1}$.

\begin{theorem}
    \label[theorem]{thm:approximate-solution}
    Let $p \in \R_{\geq 1}$ and $W \neq \emptyset$.
    Then, for every $\varepsilon > 0$, there exists $w \in W$ of polynomial encoding size in $|I|$ and the encoding size of $\varepsilon$ for some $w^* \in \argmin_{w \in W} \norm{d-w}_p$ such that $\norm{w^* - w}_1 \leq \varepsilon$.
\end{theorem}
\begin{proof}
Let $n := |\U(I)|$, and let $x^* \in \sol(I)$ be the characteristic vector of the solution chosen by the leader.
As in the proof of \Cref{thm:containment:p12infty}, we consider the polyhedron
\[
    P_{x^*} = \{w \in \mathbb R^{\U(I)} : \ell \le w \le u, \; w^\top x^* \le w^\top x \text{ for all } x \in \sol(I)\}.
\]
Let $w^* \in \arg\min \{\|d-w\|_p : w \in P_{x^*}\}$ be an optimal solution.
We now choose a rational box around $w^*$ of small diameter.
Let $M$ be the smallest integer with $M > n/\varepsilon$, and define
\[
    \ell'_e := \max\left\{\ell_e, \frac{\lfloor Mw_e^* \rfloor}{M}\right\}, \qquad
    u'_e := \min\left\{u_e, \frac{\lceil Mw_e^* \rceil}{M}\right\} \qquad
    (e \in \U(I)).
\]
Then $w^* \in [\ell',u']$, and every $w \in [\ell',u']$ satisfies
\[
    \|w-w^*\|_1 \le \frac{n}{M} < \varepsilon.
\]
Hence $\|w-w^*\|_p \leq \|w-w^*\|_1 < \varepsilon$ for every $p$-norms under consideration.
Now set $Q_{x^*} := P_{x^*} \cap \{w : \ell' \le w \le u'\}$.
If $P_{x^*}$ is nonempty, then $Q_{x^*}$ is a nonempty rational polyhedron.
Therefore, $Q_{x^*}$ has an extreme point $w'$ of polynomial bit-complexity.
Then $w'$ is a polynomial-size witness and $\|w'-w^*\|_p \le \varepsilon$.
Moreover,  $\|w'-d\|_p \le \|w^* - d\|_p + \varepsilon$.

For the maximization version, we again change $w^\top x^* \le w^\top x \text{ for all } x \in \sol(I)$ to $w^\top x^* \ge w^\top x \text{ for all } x \in \sol(I)$ and obtain the same result analogously.
\end{proof}

\section{The Complexity of Partial Inverse Feasibility Satisfiability}
\label{sec:partial-inverse-satisfiability-hardness}

In this section, we show \SigmaPtwo-completeness for a restricted version of {\sc Partial Inverse Feasibility-Satisfiability}.
We use the completeness of the restricted version in the following \Cref{sec:partial-inverse-minimization-hardness} as our base problem for the meta-reduction to \textsc{Partial Inverse Feasibility-$\Lambda$} for arbitrary $\LOP$-complete problems $\Lambda$.

As our basis, we use the $\LOP$ problem \textsc{Satisfiability (Literal Universe)} and regard it as a minimization problem.
The weight function $d$ of \textsc{Satisfiability (Literal Universe)} has no bearing here because we search for a weight function $w: \U(I) \to {\R}$ without any constraints induced by $d$.
Following the preliminaries (\Cref{sec:preliminaries}), \textsc{Satisfiability (Literal Universe)} is characterized by a CNF formula $\varphi$, universe $L$ and solution set $\sol(\varphi)$, which consists of the literals sets $L_\alpha$ for all satisfying assignments $\alpha$. 

\begin{definition}[Partial Inverse Feasibility-Satisfiability]\label[definition]{def:PIFSat}
    \textsc{Partial Inverse Feasibility-Satisfiability} is the problem of \Cref{def:PIF} for \textsc{Satisfiability (Literal Universe)}.
    The input is 
        a CNF formula $\varphi$ with literal set $L$ and clause set $C$ together with
a set of required elements $\requiredElements \subseteq \universe(\varphi)$, 
        a set of forbidden elements $\forbiddenElements \subseteq \universe(\varphi)$,
lower and upper bounds $\ell_e, u_e \in \mathbb{Q}_{\geq 0} \cup \set{\infty}$, with $\ell_e \le u_e$, for all $e \in \universe(\instance)$.
The question is whether there is a weight function $w: \U(\varphi) \to {\R}$ and a solution $S \subseteq \U(\varphi)$ such that 
    \begin{mip}
\constraint{w}{\in}{[\ell, u]}{}\\
\constraint{\requiredElements}{\subseteq}{S}{}\\
        \constraint{S \cap \forbiddenElements}{=}{\emptyset}{}\\
        \constraint{S}{\in}{{\argmin_{S' \in \sol(\varphi)}}\set{w(S')}.}{} 
    \end{mip}
\end{definition}

In the following reduction, we will construct instances of \textsc{Partial Inverse Feasibility-Satisfiability} that have a special structure.
We will make use of this structure in the following meta-reduction in \Cref{sec:partial-inverse-minimization-hardness}.
Therefore, we define \textsc{Restricted Partial Inverse Feasibility-Satisfiability}.
For this, we use CNF formulas that are always satisfiable.
We call a CNF formula $\varphi$ $z$-padded if there is a variable $z$ whose positive literal is present in all clauses of $\varphi$.
Thus, every $z$-padded CNF formula is satisfiable by setting $z = 1$.
Observe that checking whether a CNF formula is $z$-padded is doable in polynomial time.

\begin{definition}[Restricted Partial Inverse Feasibility-Satisfiability]\label[definition]{def:RPIFSat}
    \textsc{Restricted Partial Inverse Feasibility-Satisfiability (Literal Universe)} is the restriction of \textsc{Partial Inverse Feasibility-Satisfiability (Literal Universe)} in which $\varphi$ is $z$-padded and $\ell_e, u_e \in \{0,1\}$ for all $e \in L$.
\end{definition}

In the following reduction, we reduce from the canonical \SigmaPtwo-complete problem $\exists\forall$\textsc{DNF-Sat}.
Its input is a DNF formula $\psi(X,Y)$ of partitioned variables $X$ and $Y$.
The question is whether $\exists X\forall Y\psi(X,Y)$ is true.
This problem is also known as the problem $B_2$ and was shown to be \SigmaPtwo-complete by Stockmeyer \cite{DBLP:journals/tcs/Stockmeyer76} and Wrathall~\cite{DBLP:journals/tcs/Wrathall76}.

\begin{theorem}
    \label{thm:RestrictedPartialInverseFeasibilitySatisfiabilityCompleteness}
    \textsc{Restricted Partial Inverse Feasibility-Satisfiability (Literal Universe)} is \SigmaPtwo-complete.
\end{theorem}
\begin{proof}
    Containment follows from \Cref{cor:PIFcontainment} since \textsc{Satisfiability (Literal Universe)} is an $\LOP$ problem and the restricted instances can be checked in polynomial time.
    For the hardness, we show that there is a reduction from $\exists\forall$\textsc{DNF-Sat}.

        \paragraph*{Construction}
            Let $\exists X\forall Y \psi'(X,Y)$ be an $\exists\forall$\textsc{DNF-Sat} instance on variable sets $X, Y$.
            Let $\psi : = \neg \psi'$, then by De Morgan's rules, $\psi$ is a CNF formula obtained by replacing each product term $p$ of $\psi'$ by the clause $\{\overline \ell : \ell \in p\}$.
            We therefore obtain
            $$
                \exists X \ \forall Y : \psi'(X,Y) \text{ is true} \iff \exists X \ \neg\exists Y : \psi(X,Y) \text{ is true}.
            $$
            We now define the new $z$-padded CNF formula $\varphi$ by adding the positive literal $z$ to all the clauses of $\psi$. Therefore, $\varphi \equiv \psi \lor z$.
            Let $L_X$, $L_Y$, $L_z = \{z,\overline z\}$ be the literal sets of $X,Y,$ and $z$, respectively, and let $L = L_X \cup L_Y \cup L_z$ be the literal set of $\varphi$.

            We define the \textsc{Restricted Partial Inverse Feasibility-Satisfiability (Literal Universe)} instance by $(\varphi,R,F,\ell, u)$, where
            the set of required elements is $\requiredElements = \set{z}$,
            the set of forbidden elements is $\forbiddenElements =\emptyset$ and
            lower and upper bounds are
            \begin{itemize}
                \item $\ell_{x}=\ell_{\overline x}=0, u_{x}=u_{\overline x}=1$ for all $\{x,\overline x\} \in L_X$, \
                \item $\ell_{y}=\ell_{\overline y}=u_{y}=u_{\overline y}=0$ for all $\{y,\overline y\} \in L_Y$, \ 
                \item $\ell_z=u_z=1, \ell_{\overline z}=u_{\overline z}=0$. 
            \end{itemize}
            This instance is indeed a restricted one and is computable in polynomial time.
        
        \paragraph*{Correctness}
            We show that $\exists X \neg \exists Y \psi(X,Y)$ is true if and only if the defined partial inverse satisfiability instance $(\varphi,R,F,\ell, u)$ admits a feasible vector $w$ and an optimal solution~$S$.
            For the forward direction, suppose that $\exists X \neg \exists Y \psi(X,Y) \text{ is true}$.
            That is, there is an assignment~$\alpha_X$ of the variables $X$ such that $\neg\exists Y \psi(\alpha_X, Y)$ is true.
            We define a weight vector~$w$ as follows 
            \begin{itemize}
                \item for $x \in X$,
                    \begin{itemize}
                        \item if $\alpha_X(x)=1$, then $w(x)=0$ and $w(\overline x)=1$,
                        \item if $\alpha_X(x)=0$, then $w(x)=1$ and $w(\overline x)=0$; 
                    \end{itemize}
                \item for $y \in Y$, $w(y)=w(\overline y)=0$;
                \item $w(z)=1$, $w(\overline z) = 0$.
            \end{itemize}
            We define $\beta_z: \{z\} \to \{0,1\}$ with $\beta_z(z) = 1$.
            By definition, for any assignment $\beta_Y: Y \to \{0,1\}$, we have $L_{(\alpha_X, \beta_Y, \beta_z)} \in \solutionSet(\varphi)$, $\requiredElements = \set{z} \subseteq L_{(\alpha_X, \beta_Y, \beta_z)}$ and $w(L_{(\alpha_X, \beta_Y, \beta_z)})=w(z)=1$.
            It remains to argue that $L_{(\alpha_X, \beta_Y, \beta_z)}$ has minimal weight among all literal sets corresponding to feasible solutions of $\varphi$, i.e., $w(S) \geq 1 ~\forall S \in \solutionSet(\varphi)$.
            Consider any $S \in \solutionSet(\varphi)$.
            First, the weights~$w_e$ fulfill the bounds $\ell_e, u_e$ for all $e \in L$.
            If $z \in S$, then $w(S) \geq w(z) = 1$ because $\ell_e \geq 0$ for all $e \in L_X \cup L_Y$.
            Thus, such a solution $S$ cannot have lower weight than $L_{(\alpha_X, \beta_Y, \beta_z)}$.
            Otherwise, $z \notin S$.
            Recall that $\varphi \equiv \psi \lor z$ by adding $z$ to all clauses in $\psi$.
            By assumption, $\neg \exists Y \psi(\alpha_X,Y)$ is true, hence $S \cap L_X \neq L_{(\alpha_X, \beta_Y, \beta_z)} \cap L_X$.
            Therefore, there is a literal $\lambda \in L_X$ on which $S$ and $L_{(\alpha_X, \beta_Y, \beta_z)}$ differ.
            Since $w(\lambda) = 1$, $w(S) \geq 1 = w(L_{(\alpha_X, \beta_Y, \beta_z)})$.
            
            For the backward direction, let $w, S$ be a feasible solution to the partial inverse satisfiability instance.
            Due to $\requiredElements = \set{z} \subseteq S$, we have that $S \in \sol(\varphi)$ independent of the solution on $X$ and~$Y$.
            However, $S \in \argmin_{S' \in \sol(\varphi)} w(S')$.
            Let $\alpha_X$ denote the assignment on $X$ in~$S$.
We claim that $\neg\exists Y \psi(\alpha_X, Y)$ is true.
            For contradiction, assume there is an assignment $\beta_Y: Y \to \{0,1\}$ such that $\psi(\alpha_X, \beta_Y)$ is true.
            By definition of $\varphi$, a solution $S' = L_{(\alpha_X,\beta_Y)} \cup \{\overline z\}$ would satisfy $\varphi$ while
            $w(S') = w(S)-1$.
            This contradicts $S \in \argmin_{S' \in \sol}\set{w(S')}$ and $w,S$ being a feasible solution.
\end{proof}

\begin{corollary}
    \label[corollary]{cor:PartialInverseFeasibilitySatisfiabilityCompleteness}
    \textsc{Partial Inverse Feasibility-Satisfiability} is \SigmaPtwo-complete.
\end{corollary}

\begin{remark}
    The reduction from $\exists\forall$\textsc{DNF-3Sat} to \textsc{Partial Inverse Feasibility-Sat\-is\-fi\-abil\-ity (Literal Universe)} in the proof of \Cref{thm:RestrictedPartialInverseFeasibilitySatisfiabilityCompleteness} holds under the following restrictions:
    \begin{itemize}
        \item
        All lower and upper bounds are in $\{0,1\}$.
        Only the weights of $L_X$ are not fixed; they lie in the interval $[0,1]$.
        The literals $L_Y$ have fixed weight $0$, $z$ has fixed weight $1$ and $\overline z$ has fixed weight $0$.
        \item If every product term of $\psi'$ has three literals, then every clause in $\varphi$ has four literals.
        Since $\exists\forall$\textsc{DNF-3-Sat} remains \SigmaPtwo-complete \cite{DBLP:journals/tcs/Wrathall76}, \textsc{Restricted Partial Inverse Feasibility-Satisfiability} is \SigmaPtwo-complete under 4-CNF. \end{itemize}
\end{remark}

\begin{remark}
    \label[remark]{rem:SAT-reduction-F-one-R-zero}
    Note that in the reduction from $\exists\forall$\textsc{DNF-3Sat} to {\sc Partial Inverse Feas\-ibil\-ity-Sat\-is\-fi\-abil\-ity (Literal Universe)} in the proof of \Cref{thm:RestrictedPartialInverseFeasibilitySatisfiabilityCompleteness} requiring the element $z$ to be in the solution is equivalent to forbidding the element $\overline z$ from the solution.
    Therefore, all the arguments in the proof are valid for both, $R = \{z\}, F = \emptyset$ and $R = \emptyset, F = \{\overline z\}$ and we obtain $\SigmaPtwo$-hardness for both versions.
\end{remark}

\section{The Complexity of Partial Inverse Feasibility Problems based on Minimization Problems}
\label{sec:partial-inverse-minimization-hardness}

Next, we show the meta-reduction for \textsc{Partial Inverse Feasibility-$\Lambda$} for arbitrary $\LOP$-complete minimization problems $\Lambda$ using tight instances.
There, the threshold-feasible solutions are the optimal solutions, see Lemma~\ref{lem:tight}.
For $d \equiv 0$ and $t \equiv 0$, yes-instances of \textsc{Satisfiability} are tight.
Therefore, we use $z$-padded \textsc{Satisfiability} instances, which are yes-instances; if we would use no-instances, then the resulting optimal solutions might be not corresponding to the threshold-feasible solutions, e.g. in \textsc{Vertex Cover}.

\begin{theorem}
\label{th:PIFLambda}
    For all $\LOP$-complete minimization problems $\Lambda$, the problem {\sc Partial Inverse Feasibility-$\Lambda$} is \SigmaPtwo-complete.
\end{theorem}

We prove this theorem by using a tight solution-embedding reduction from {\sc Satisfiability} to $\Lambda$ for the construction of an instance of {\sc Partial Inverse Feasibility-$\Lambda$} from one of {\sc Restricted Partial Inverse Feasibility-Satisfiability}.
When mapping the bounds for the weight modifications $w$, we add large multiples of nominal weights $d$ to all bounds, thus ensuring that only optimal solutions of the $\Lambda$ instance will be candidate solutions for {\sc Partial Inverse Feasibility-$\Lambda$}.
Among these candidate solutions, the bound terms shared between universe elements and their corresponding embedded elements establish a correspondence between the feasibility of the instances of {\sc Restricted Partial Inverse Feasibility-Satisfiability} and {\sc Partial Inverse Feasibility-$\Lambda$}.

\begin{proof}
    Let an $\LOP$-complete problem $\Lambda=(\instanceSet, \universe, \solutionSet, d, t, \min)$ be given.
    Containment follows from \Cref{cor:PIFcontainment}.
    Since $\Lambda$ is $\LOP$-complete, there is a polynomial-time tight solution-embedding reduction $(g, f)$ from \textsc{Satisfiability} to $\Lambda$ that maps satisfiable CNF formulas $\varphi$ with universe $\overline{\universe}(\varphi)$ and solution set $\overline{\solutionSet}(\varphi)$ to instances $I:=g(\varphi) \in \instanceSet$ of~$\Lambda$ such that 
    \[ \set{f(S): S \in \overline{\solutionSet}(\varphi)} = \set{S' \cap \universeEmb: S' \in \solutionSetOpt(g(\varphi))}\]
    where $\universeEmb = f(\overline{\universe}(\varphi)) \subseteq \universe(I)$.
Given a $z$-padded instance $\varphi$, we know that $\varphi$ is satisfiable.
    
We construct a reduction from {\sc Restricted Partial Inverse Feasibility-Sat\-is\-fi\-abil\-ity} to {\sc Partial Inverse Feasibility-$\Lambda$}.
    For this, we use the tight solution-embedding reduction between {\sc Satisfiability} and $\Lambda$.
    
    \paragraph*{Construction} 
    Let $(\varphi, \overline{\requiredElements}, \overline{\forbiddenElements},\overline{\ell},\overline{u})$ be an instance of {\sc Restricted Partial Inverse Feas\-ib\-il\-ity-Sat\-is\-fi\-abil\-ity}.
We define an instance $(\instance, \requiredElements, \forbiddenElements, \ell, u)$ of {\sc Partial Inverse Feasibility-$\problem$} based on a tight solution-embedding reduction:
    Let $n=\abs{\universe(\instance)}$.
    We write $d=d^{(\instance)}$.
    Note that $d$ is integer.
    \begin{itemize}
        \item $I$ is given by $I:= g(\varphi)$.
        \item The required and forbidden elements of {\sc Partial Inverse Feasibility-$\Lambda$} are the images of the respective required and forbidden elements in {\sc Restricted Partial Inverse Feasibility-Satisfiability}, i.e. ${\requiredElements} = f(\overline{\requiredElements})$ and ${\forbiddenElements} = f(\overline{\forbiddenElements})$ respectively.
        \item The definition of the bounds for weight modifications depends on whether the respective element is in $\universeEmb$.
        Let ${\ell}_e =(2n+1)d_e + {\ell}_{f^{-1}(e)}$ and ${u}_e = (2n+1)d_e +{u}_{f^{-1}(e)}$ for $e \in \universeEmb$
        and ${\ell}_e={u}_e=(2n+1)d_e$ otherwise.
\item The threshold $t^{(\instance)}$ is discarded.
    \end{itemize}

    This transformation is computable in polynomial time because $g$ and $f(\universe(\varphi))$ are polynomial-time computable by assumption.

    \paragraph*{Correctness}
We first show two claims:

    \begin{claim}
        For all $S \in \sol(I)\setminus \solutionSetOpt(\instance)$, $S' \in \solutionSetOpt(I)$ and $w \in [\ell, u]$, we have $w(S) > w(S')$. 
    \end{claim}
    \begin{claimproof}
        First, $d(S) \geq d(S') + 1$ holds by definition of $\solutionSetOpt$ and the integrality of $d$.
        For all $T \in \sol(\instance)$, by definition of $\ell, u$ we have $w(T) \in [(2n+1)d(T), (2n+1)d(T)+n]$ .
        Thus, 
        \[ w(S) \geq  (2n+1) d(S) \geq  (2n+1) (d(S')+1) > (2n+1) d(S') + n \geq w(S').\]
    \end{claimproof}
    
    \begin{claim}
        For all $w \in [{\ell}, {u}]$, it holds $\argmin_{S \in \sol(I)} w(S) \subseteq \solutionSetOpt(I)$.
    \end{claim}
    \begin{claimproof}
        Any $S \in \argmin_{S \in \sol(I)}$ that is in $\solutionSet(\instance) \setminus \solutionSetOpt(\instance)$ would contradict the previous claim.
    \end{claimproof}

    Next, we show
    \begin{align*}
        & \exists w \in [\ell, u], S \in \solutionSet(\instance): \requiredElements \subseteq S, \forbiddenElements \cap S = \emptyset, w(S) \leq w(S') ~\forall S' \in \solutionSet(\instance) \\
        \Leftrightarrow ~ & \exists {w} \in [{\ell}, {u}], S \in \solutionSetOpt(\instance): \requiredElements \subseteq S, \forbiddenElements \cap S = \emptyset, {w}(S) \leq {w}(S') ~\forall S' \in \solutionSetOpt(\instance).
    \end{align*}
    The forward implication follows from the second claim.
    For the reverse implication, first use the first claim to see that the chosen $S \in \solutionSetOpt(\instance)$ is minimal with respect to $w$ also among all $S' \in \solutionSet(\instance)$.
    The existence of $w, S$ then remains true when enlarging the search space for $S$.

    We can continue the equivalence chain by using the solution-embedding property to restrict the solution to the embedded universe.
    Note that $d^{(I)}(S)=d^{(I)}(S')$ for all $S, S' \in \solutionSetOpt(I)$ by definition of $\solutionSetOpt(I)$.
    For the first equivalence, we subtract/add $(2n+1)d^{(I)}(S)$ from/to both $w(S)$ and $w(S')$  based on the definition of $\ell, u$.
    The second equivalence follows from the tight solution-embedding reduction.
    Due to  $R, F \subseteq \universeEmb$ by definition of $R$ and $F$, we have $R \subseteq S$ if and only if $\overline{R} \subseteq f^{-1}(S \cap \universeEmb)$ as well as $F \cap S = \emptyset$ if and only if $\overline{F} \cap f^{-1}(S \cap \universeEmb)=\emptyset$.
    \begin{align*}
        ~ & \exists {w} \in [{\ell}, {u}], S \in \solutionSetOpt(\instance): \requiredElements \subseteq S, \forbiddenElements \cap S = \emptyset, {w}(S) \leq {w}(S') ~\forall S' \in \solutionSetOpt(\instance)\\   
        \Leftrightarrow ~ & \exists \overline{w} \in [\overline{\ell}, \overline{u}], S \in {\solutionSetOpt}(\instance): \\
        & \qquad\qquad 
        {\requiredElements} \subseteq S, {\forbiddenElements} \cap S = \emptyset, \overline{w}(f^{-1}(S\cap \universeEmb)) \leq \overline{w}(f^{-1}(S' \cap \universeEmb)) ~\forall S' \in {\solutionSetOpt}(\instance) \\
        \Leftrightarrow ~ & \exists \overline{w} \in [\overline{\ell}, \overline{u}], S \in \overline{\solutionSet}(\varphi): \overline{\requiredElements} \subseteq S, \overline{\forbiddenElements} \cap S = \emptyset, \overline{w}(S) \leq \overline{w}(S') ~\forall S' \in \overline{\solutionSet}(\varphi) 
    \end{align*}

    Note that the very first and very last statement by definition state that the instance $(\instance, \requiredElements, \forbiddenElements, \ell, u)$ of {\sc Partial Inverse Feasibility-$\Lambda$} and the instance $(\varphi, \overline{\requiredElements}, \overline{\forbiddenElements},\overline{\ell},\overline{u})$ of {\sc Restricted Partial Inverse Feasibility-Satisfiability} are yes-instances, respectively.
\end{proof}

\begin{corollary}
\label[corollary]{PIFpnorm}
    For all $\LOP$-complete minimization problems $\Lambda$, {\sc $p$-norm Partial Inverse-$\Lambda$ } is \SigmaPtwo-hard.
    If $p \in \{1,2,\infty\}$, then for all $\LOP$-complete minimization problems $\Lambda$, {\sc $p$-norm Partial Inverse-$\Lambda$ } is \SigmaPtwo-complete.
\end{corollary}

\begin{remark}
\label[remark]{LAMBDA-reduction-R-one-F-zero-and-F-one-R-zero}
The previous result also holds even if $\abs{\requiredElements}=1$ and $\forbiddenElements=\emptyset$ and by \Cref{rem:SAT-reduction-F-one-R-zero} also even if $\abs{\forbiddenElements}=1$ and $\requiredElements=\emptyset$.
    Therefore, the same reduction shows also the hardness of the corresponding robust preprocessing problem of the minimization problem $\Lambda$.
\end{remark}

\section{The Complexity of Partial Inverse Problems Based on Maximization Problems}
\label{sec:maximization}

In this section, we use duality, as described in Section \ref{par:duality}, to prove the analogues of \Cref{th:PIFLambda} and \Cref{PIFpnorm} for maximization problems. 
Let $\Lambda=(\I,\U,\sol,d,\max)$ be an \LOP-complete maximization problem, and let $\Lambda^D=(\I,\U,\sol^D,d,\min)$ be its dual.
By~\cite[Theorem~44]{DBLP:journals/corr/abs-2611-11375}, $\Lambda^D$ is $\LOP$-complete.
Moreover, using the definition from \Cref{rem:PIF-max}, the map
\begin{equation}\label{IRF}     
    (I,R,F,\ell,u) \longmapsto (I,F,R,\ell,u)
\end{equation}
is a polynomial-time bijection between instances of \textsc{Partial Inverse Feasibility}-$\Lambda$ and instances of \textsc{Partial Inverse Feasibility}-$\Lambda^D$, and it preserves yes-instances.
Indeed, if $S \in \sol(I)$, then $\bar S = (\U(I) \setminus S) \in \sol^D(I)$, and, for every weight vector $w$,
$$
    S \in \argmax_{T \in \sol(I)} w(T)     \quad\Longleftrightarrow\quad     \bar S \in \argmin_{T \in \sol^D(I)} w(T).
$$
Also, $R \subseteq S$ and $S \cap F = \emptyset$ hold if and only if $F \subseteq \bar S$ and $\bar S \cap R = \emptyset$, respectively.

\begin{corollary}[Maximization version of Theorem~\ref{th:PIFLambda}]
     For all $\LOP$-complete maximization problems $\Lambda$, {\sc Partial Inverse Feasibility-$\Lambda$} is \SigmaPtwo-complete.
\end{corollary}
\begin{proof}
    Let $\Lambda$ be \LOP-complete and maximization, and consider its dual $\Lambda^D$.  
    The latter is an \LOP-complete minimization problem.  
    Hence, by the minimization case of Theorem~\ref{th:PIFLambda}, \textsc{Partial Inverse Feasibility}-$\Lambda^D$ is \SigmaPtwo-hard.
    Applying the inverse of mapping~\ref{IRF} reduces this problem in polynomial time to \textsc{Partial Inverse Feasibility}-$\Lambda$. 
    Thus, the latter problem is \SigmaPtwo-hard and containment follows from \Cref{cor:PIFcontainment}.
\end{proof}

\begin{corollary}[Maximization version of Corollary~\ref{PIFpnorm}]
    For all $\LOP$-complete maximization problems $\Lambda$, {\sc $p$-norm Partial Inverse-$\Lambda$ } is \SigmaPtwo-hard.
    If $p \in \{1,2,\infty\}$, then for all $\LOP$-complete maximization problems $\Lambda$, {\sc $p$-norm Partial Inverse-$\Lambda$ } is \SigmaPtwo-complete.
\end{corollary}
\begin{proof}
    Containment for $p \in \{1,2,\infty\}$ follows from \Cref{thm:containment:p12infty}.
    Now, mapping~\eqref{IRF} leaves the instance $I$, the nominal weight vector $d$, and the bounds $[\ell,u]$ unchanged.  
    It consequently preserves the objective value $\lVert d-w\rVert_p$.  
    Thus, it is also a polynomial-time reduction from $p$-norm \textsc{Partial Inverse}-$\Lambda^D$ to
    $p$-norm \textsc{Partial Inverse}-$\Lambda$.  
    Since $\Lambda^D$ is \LOP-complete, the minimization case of Corollary~\ref{PIFpnorm} applies to $\Lambda^D$,
    which proves the claim.
\end{proof}

Together with the minimization proofs of Theorem~\ref{th:PIFLambda} and Corollary~\ref{PIFpnorm} in Section~\ref{sec:partial-inverse-minimization-hardness}, this completes the proofs of \SigmaPtwo-hardness for both {\sc Partial Inverse Feasibility-$\Lambda$} and  {\sc $p$-norm Partial Inverse-$\Lambda$ } for all \LOP-complete problems $\Lambda$.

\begin{remark}[Duality and Robust Preprocessing]
    Since by \Cref{LAMBDA-reduction-R-one-F-zero-and-F-one-R-zero}, we have completeness for both versions with $|R| = 1, |F| = 0$ and $|F| = 1, |R| = 0$, we obtain completeness for both of the corresponding robust preprocessing problems for maximization $\LOP$ problems.
    That is, it is $\SigmaPtwo$-complete to decide whether a given element $e'$ belongs to some optimal solution and to decide whether a given element $e'$ is not contained in some optimal solution.
\end{remark}

\section{Conclusion}

We introduced a general definition for $p$-norm partial inverse problems based on $\LOP$ problems.
We also defined the corresponding partial inverse feasibility problems as well as robust preprocessing problems.

First, we showed that $p$-norm partial inverse problems based on $\LOP$ problems are contained in $\SigmaPtwo$ for $p \in \{1,2,\infty\}$, and we showed that there exists a vector of polynomial bit-complexity that is arbitrarily close to the optimum for all other~$p \geq 1$.
As a direct consequence, partial inverse feasibility problems and robust preprocessing problems based on $\LOP$ problems are contained in $\SigmaPtwo$ as well.

We proceeded with showing the hardness of partial inverse feasibility problems and robust preprocessing problems.
For this, we started with the canonical $\SigmaPtwo$-complete problem $\exists\forall3$-DNF-SAT and presented a reduction to $\textsc{Partial Inverse Feasibility-Satisfiability}$, in which all instances are $z$-padded formulas, all weight bounds are in $\{0,1\}$, and only one element is required while none are forbidden (or only one element is forbidden while none are required).
Since $z$-padded formulas are always satisfiable, these instances are tight.
Having these well-structured instances, we were able to construct a meta-reduction for every $\LOP$-complete minimization problem by using the tight solution-embedding reduction from \textsc{Satisfiability}.
At last, we showed the $\SigmaPtwo$-hardness for $\LOP$-complete maximization problems by utilizing the $\LOP$ duality notion.

Since the partial inverse feasibility problem is already $\SigmaPtwo$-hard, it is hard to find any weight vector $w$, let alone an optimal $w^*$ for the $p$-norm partial inverse problem.
As already mentioned in \Cref{rem:PIF-bounds}, the bounds $[\ell, u]$ increase the complexity for partial inverse feasibility problems.
Therefore, it would be of interest to show either tractability or hardness results if the bounds are relaxed, i.e. for the unbounded version of both, the partial inverse feasibility problem and the $p$-norm partial inverse problem, for any $\LOP$-complete problem.
Since all of our reductions rely on having lower and upper bounds, we currently do not know anything about these variants concerning the hardness.
We know, however, that they are contained in {\SigmaPtwo} for $p \in \{1,2,\infty\}$ as proven in this paper.
Furthermore, as observed in \Cref{rem:PIF-bounds}, the complexity of the partial inverse feasibility and $p$-norm partial inverse problems might separate, i.e. that the feasibility problem remains in $\NPS$ and thus in $\NP$ while the $p$-norm partial inverse problem might still remain \SigmaPtwo-complete.
\Cref{rem:PIF-bounds} also indicates a possible difference between optimistic and pessimistic variants.
While the optimistic variant is an $\NPS$ question by setting $w \equiv 0$, this is not directly true for the pessimistic variant since solutions that do not satisfy the required and forbidden elements constraints need to be excluded.

\paragraph*{Declaration of generative AI and AI-assisted technologies in the manuscript preparation process}
During the preparation of this work the authors used Claude Opus 5.5 in order to assist with proofreading the manuscript, language editing, enhancing the clarity and presentation of the text, and conducting preliminary sanity checks on the mathematical proofs.
After using this tool, the authors reviewed and edited the content rigorously and take full responsibility for the content of the published article.

\bibliographystyle{plainurl}

\begin{thebibliography}{10}

\bibitem{DBLP:journals/ior/AhujaO01}
Ravindra~K. Ahuja and James~B. Orlin.
\newblock Inverse optimization.
\newblock {\em Oper. Res.}, 49(5):771--783, 2001.
\newblock URL: \url{https://doi.org/10.1287/opre.49.5.771.10607}, \href
  {https://doi.org/10.1287/OPRE.49.5.771.10607}
  {\path{doi:10.1287/OPRE.49.5.771.10607}}.

\bibitem{DBLP:journals/informs/BodurCZ22}
Merve Bodur, Timothy C.~Y. Chan, and Ian~Yihang Zhu.
\newblock Inverse mixed integer optimization: Polyhedral insights and trust
  region methods.
\newblock {\em {INFORMS} J. Comput.}, 34(3):1471--1488, 2022.
\newblock URL: \url{https://doi.org/10.1287/ijoc.2021.1138}, \href
  {https://doi.org/10.1287/IJOC.2021.1138} {\path{doi:10.1287/IJOC.2021.1138}}.

\bibitem{DBLP:journals/dagstuhl-reports/BrotcorneBHH22}
Luce Brotcorne, Christoph Buchheim, Dick den Hertog, and Dorothee Henke.
\newblock Optimization at the second level (dagstuhl seminar 22441).
\newblock {\em Dagstuhl Reports}, 12(10):207--224, 2022.
\newblock URL: \url{https://doi.org/10.4230/DagRep.12.10.207}, \href
  {https://doi.org/10.4230/DAGREP.12.10.207}
  {\path{doi:10.4230/DAGREP.12.10.207}}.

\bibitem{buchheim2025feasibility}
Christoph Buchheim and Lowig~T Duer.
\newblock On the feasibility of generalized inverse linear programs.
\newblock {\em arXiv preprint arXiv:2511.04549}, 2025.

\bibitem{DBLP:journals/siamjo/BulutR21}
Aykut Bulut and Ted~K. Ralphs.
\newblock On the complexity of inverse mixed integer linear optimization.
\newblock {\em {SIAM} J. Optim.}, 31(4):3014--3043, 2021.
\newblock \href {https://doi.org/10.1137/20M1377369}
  {\path{doi:10.1137/20M1377369}}.

\bibitem{DBLP:journals/mp/BurtonT92}
D.~Burton and Philippe~L. Toint.
\newblock On an instance of the inverse shortest paths problem.
\newblock {\em Math. Program.}, 53:45--61, 1992.
\newblock \href {https://doi.org/10.1007/BF01585693}
  {\path{doi:10.1007/BF01585693}}.

\bibitem{DBLP:journals/eor/CaiDYZ08}
Mao{-}cheng Cai, C.~W. Duin, Xiaoguang Yang, and Jianzhong Zhang.
\newblock The partial inverse minimum spanning tree problem when weight
  increase is forbidden.
\newblock {\em Eur. J. Oper. Res.}, 188(2):348--353, 2008.
\newblock URL: \url{https://doi.org/10.1016/j.ejor.2007.04.031}, \href
  {https://doi.org/10.1016/J.EJOR.2007.04.031}
  {\path{doi:10.1016/J.EJOR.2007.04.031}}.

\bibitem{DBLP:journals/ior/ChanMZ25}
Timothy C.~Y. Chan, Rafid Mahmood, and Ian~Yihang Zhu.
\newblock Inverse optimization: Theory and applications.
\newblock {\em Oper. Res.}, 73(2):1046--1074, 2025.
\newblock URL: \url{https://doi.org/10.1287/opre.2022.0382}, \href
  {https://doi.org/10.1287/OPRE.2022.0382} {\path{doi:10.1287/OPRE.2022.0382}}.

\bibitem{DBLP:journals/eor/ChanasZ02}
Stefan Chanas and Pawel Zielinski.
\newblock The computational complexity of the criticality problems in a network
  with interval activity times.
\newblock {\em Eur. J. Oper. Res.}, 136(3):541--550, 2002.
\newblock \href {https://doi.org/10.1016/S0377-2217(01)00048-0}
  {\path{doi:10.1016/S0377-2217(01)00048-0}}.

\bibitem{dempe2020bilevel}
Stephan Dempe and Alain Zemkoho.
\newblock Bilevel optimization.
\newblock In {\em Springer optimization and its applications}, volume 161,
  pages 1--672. Springer, 2020.

\bibitem{DBLP:journals/corr/abs-2510-17624}
Felix Engelhardt, Jannis Kurtz, S.~Ilker Birbil, and Ted~K. Ralphs.
\newblock Counterfactual explanations for integer optimization problems.
\newblock {\em CoRR}, abs/2510.17624, 2025.
\newblock URL: \url{https://doi.org/10.48550/arXiv.2510.17624}, \href
  {https://arxiv.org/abs/2510.17624} {\path{arXiv:2510.17624}}, \href
  {https://doi.org/10.48550/ARXIV.2510.17624}
  {\path{doi:10.48550/ARXIV.2510.17624}}.

\bibitem{DBLP:journals/rairo/Gassner10}
Elisabeth Gassner.
\newblock The partial inverse minimum cut problem with \emph{L}
  \({}_{\mbox{1}}\)-norm is strongly {NP}-hard.
\newblock {\em {RAIRO} Oper. Res.}, 44(3):241--249, 2010.
\newblock URL: \url{https://doi.org/10.1051/ro/2010017}, \href
  {https://doi.org/10.1051/RO/2010017} {\path{doi:10.1051/RO/2010017}}.

\bibitem{DBLP:conf/esa/GruneHRW26}
Christoph Gr{\"{u}}ne, Dorothee Henke, Eva Rotenberg, and Lasse Wulf.
\newblock The complexity of stackelberg pricing games.
\newblock In Philip Bille, Seth Pettie, and Sabine Storandt, editors, {\em 34th
  Annual European Symposium on Algorithms, {ESA} 2026, L'Aquila, Italy, August
  31 - September 4, 2026}, volume 388 of {\em LIPIcs}, pages 141:1--141:16.
  Schloss Dagstuhl - Leibniz-Zentrum f{\"{u}}r Informatik, 2026.
\newblock URL: \url{https://doi.org/10.4230/LIPIcs.ESA.2026.141}, \href
  {https://doi.org/10.4230/LIPICS.ESA.2026.141}
  {\path{doi:10.4230/LIPICS.ESA.2026.141}}.

\bibitem{DBLP:journals/corr/abs-2602-12350}
Christoph Gr{\"{u}}ne, Berit Johannes, James~B. Orlin, and Lasse Wulf.
\newblock Completeness in the polynomial hierarchy and {PSPACE} for many
  natural problems derived from {NP}.
\newblock {\em CoRR}, abs/2602.12350, 2026.
\newblock URL: \url{https://doi.org/10.48550/arXiv.2602.12350}, \href
  {https://arxiv.org/abs/2602.12350} {\path{arXiv:2602.12350}}, \href
  {https://doi.org/10.48550/ARXIV.2602.12350}
  {\path{doi:10.48550/ARXIV.2602.12350}}.

\bibitem{DBLP:journals/corr/abs-2611-11375}
Christoph Gr{\"{u}}ne, James~B. Orlin, and Lasse Wulf.
\newblock Linear objective problems: A complexity framework for bilevel
  optimization.
\newblock {\em CoRR}, abs/2611.11375, 2026.
\newblock URL: \url{https://doi.org/10.48550/arXiv.2611.11375}, \href
  {https://arxiv.org/abs/2611.11375} {\path{arXiv:2611.11375}}, \href
  {https://doi.org/10.48550/ARXIV.2611.11375}
  {\path{doi:10.48550/ARXIV.2611.11375}}.

\bibitem{DBLP:journals/corr/abs-2511-04308}
Christoph Gr{\"{u}}ne and Femke Pfaue.
\newblock A compendium of reductions: reductions.network.
\newblock {\em CoRR}, abs/2511.04308, 2025.
\newblock URL: \url{https://doi.org/10.48550/arXiv.2511.04308}, \href
  {https://arxiv.org/abs/2511.04308} {\path{arXiv:2511.04308}}, \href
  {https://doi.org/10.48550/ARXIV.2511.04308}
  {\path{doi:10.48550/ARXIV.2511.04308}}.

\bibitem{DBLP:conf/ipco/GruneW25}
Christoph Gr{\"{u}}ne and Lasse Wulf.
\newblock Completeness in the polynomial hierarchy for many natural problems in
  bilevel and robust optimization.
\newblock In Nicole Megow and Amitabh Basu, editors, {\em Integer Programming
  and Combinatorial Optimization - 26th International Conference, {IPCO} 2025,
  Baltimore, MD, USA, June 11-13, 2025, Proceedings}, volume 15620 of {\em
  Lecture Notes in Computer Science}, pages 256--269. Springer, 2025.
\newblock \href {https://doi.org/10.1007/978-3-031-93112-3\_19}
  {\path{doi:10.1007/978-3-031-93112-3\_19}}.

\bibitem{DBLP:conf/mfcs/GruneW25}
Christoph Gr{\"{u}}ne and Lasse Wulf.
\newblock On the complexity of recoverable robust optimization in the
  polynomial hierarchy.
\newblock In Pawel Gawrychowski, Filip Mazowiecki, and Michal Skrzypczak,
  editors, {\em 50th International Symposium on Mathematical Foundations of
  Computer Science, {MFCS} 2025, Warsaw, Poland, August 25-29, 2025}, volume
  345 of {\em LIPIcs}, pages 52:1--52:18. Schloss Dagstuhl - Leibniz-Zentrum
  f{\"{u}}r Informatik, 2025.
\newblock URL: \url{https://doi.org/10.4230/LIPIcs.MFCS.2025.52}, \href
  {https://doi.org/10.4230/LIPICS.MFCS.2025.52}
  {\path{doi:10.4230/LIPICS.MFCS.2025.52}}.

\bibitem{DBLP:journals/tcs/GruneW26}
Christoph Gr{\"{u}}ne and Lasse Wulf.
\newblock The complexity of blocking all solutions.
\newblock {\em Theor. Comput. Sci.}, 1069:115820, 2026.
\newblock URL: \url{https://doi.org/10.1016/j.tcs.2026.115820}, \href
  {https://doi.org/10.1016/J.TCS.2026.115820}
  {\path{doi:10.1016/J.TCS.2026.115820}}.

\bibitem{DBLP:journals/jco/Heuberger04}
Clemens Heuberger.
\newblock Inverse combinatorial optimization: {A} survey on problems, methods,
  and results.
\newblock {\em J. Comb. Optim.}, 8(3):329--361, 2004.
\newblock URL: \url{https://doi.org/10.1023/B:JOCO.0000038914.26975.9b}, \href
  {https://doi.org/10.1023/B:JOCO.0000038914.26975.9B}
  {\path{doi:10.1023/B:JOCO.0000038914.26975.9B}}.

\bibitem{DBLP:journals/mp/Jeroslow85}
Robert~G. Jeroslow.
\newblock The polynomial hierarchy and a simple model for competitive analysis.
\newblock {\em Math. Program.}, 32(2):146--164, 1985.
\newblock \href {https://doi.org/10.1007/BF01586088}
  {\path{doi:10.1007/BF01586088}}.

\bibitem{johannes2011new}
Berit Johannes.
\newblock New classes of complete problems for the second level of the
  polynomial hierarchy.
\newblock 2011.

\bibitem{JohannesOrlin2013PI}
Berit Johannes and James~B. Orlin.
\newblock Partial inverse optimization is much harder than inverse
  optimization.
\newblock Unpublished working paper, Sloan School of Management, MIT, 2013.
\newblock URL:
  \url{https://mitsloan.mit.edu/shared/ods/documents?PublicationDocumentID=10994}.

\bibitem{karasan2003robust}
Oya~E Kara\c{s}an, Mustafa~{\c{C}}. Pinar, and Hande Yaman.
\newblock The robust shortest path problem with interval data.
\newblock 2003.
\newblock URL: \url{https://optimization-online.org/?p=8780}.

\bibitem{kasperski2016robust}
Adam Kasperski and Pawe{\l} Zieli{\'n}ski.
\newblock Robust discrete optimization under discrete and interval uncertainty:
  A survey.
\newblock In {\em Robustness analysis in decision aiding, optimization, and
  analytics}, pages 113--143. Springer, 2016.

\bibitem{DBLP:journals/ejco/KleinertLLS21}
Thomas Kleinert, Martine Labb{\'{e}}, Ivana Ljubic, and Martin Schmidt.
\newblock A survey on mixed-integer programming techniques in bilevel
  optimization.
\newblock {\em {EURO} J. Comput. Optim.}, 9:100007, 2021.
\newblock URL: \url{https://doi.org/10.1016/j.ejco.2021.100007}, \href
  {https://doi.org/10.1016/J.EJCO.2021.100007}
  {\path{doi:10.1016/J.EJCO.2021.100007}}.

\bibitem{lai2003complexity}
T~Lai and James Orlin.
\newblock The complexity of preprocessing.
\newblock {\em Research Report of Sloan School of Mangement}, 2003.

\bibitem{DBLP:journals/jors/LaiS99}
Tsung{-}Chyan Lai and Yuri~N. Sotskov.
\newblock Sequencing with uncertain numerical data for makespan minimisation.
\newblock {\em J. Oper. Res. Soc.}, 50(3):230--243, 1999.
\newblock URL: \url{https://doi.org/10.1057/palgrave.jors.2600690}, \href
  {https://doi.org/10.1057/PALGRAVE.JORS.2600690}
  {\path{doi:10.1057/PALGRAVE.JORS.2600690}}.

\bibitem{DBLP:journals/orl/LamperskiS15}
Jourdain~B. Lamperski and Andrew~J. Schaefer.
\newblock A polyhedral characterization of the inverse-feasible region of a
  mixed-integer program.
\newblock {\em Oper. Res. Lett.}, 43(6):575--578, 2015.
\newblock URL: \url{https://doi.org/10.1016/j.orl.2015.08.010}, \href
  {https://doi.org/10.1016/J.ORL.2015.08.010}
  {\path{doi:10.1016/J.ORL.2015.08.010}}.

\bibitem{ley2025solving}
Eva Ley, Nikolas Lykourinos, Maximilian Merkert, and Andreas~M Tillmann.
\newblock Solving the partial inverse knapsack problem.
\newblock {\em Preprint (Optimization Online)}, 2025.

\bibitem{DBLP:journals/jgo/LeyM25}
Eva Ley and Maximilian Merkert.
\newblock Solution methods for partial inverse combinatorial optimization
  problems in which weights can only be increased.
\newblock {\em J. Glob. Optim.}, 93(1):263--298, 2025.
\newblock URL: \url{https://doi.org/10.1007/s10898-025-01529-x}, \href
  {https://doi.org/10.1007/S10898-025-01529-X}
  {\path{doi:10.1007/S10898-025-01529-X}}.

\bibitem{ley2026integral}
Eva Ley and Maximilian Merkert.
\newblock Integral inverse optimization problems.
\newblock 2026.
\newblock URL: \url{https://optimization-online.org/?p=33985}.

\bibitem{DBLP:conf/focs/MeyerS72}
Albert~R. Meyer and Larry~J. Stockmeyer.
\newblock The equivalence problem for regular expressions with squaring
  requires exponential space.
\newblock In {\em 13th Annual Symposium on Switching and Automata Theory,
  College Park, Maryland, USA, October 25-27, 1972}, pages 125--129. {IEEE}
  Computer Society, 1972.
\newblock \href {https://doi.org/10.1109/SWAT.1972.29}
  {\path{doi:10.1109/SWAT.1972.29}}.

\bibitem{DBLP:books/daglib/0072413}
Christos~H. Papadimitriou.
\newblock {\em Computational complexity}.
\newblock Addison-Wesley, 1994.

\bibitem{DBLP:journals/disopt/RolandFS13}
Julien Roland, Jos{\'{e}}~Rui Figueira, and Yves~De Smet.
\newblock The inverse \{0, 1\}\{0, 1\}-knapsack problem: Theory, algorithms and
  computational experiments.
\newblock {\em Discret. Optim.}, 10(2):181--192, 2013.
\newblock URL: \url{https://doi.org/10.1016/j.disopt.2013.03.001}, \href
  {https://doi.org/10.1016/J.DISOPT.2013.03.001}
  {\path{doi:10.1016/J.DISOPT.2013.03.001}}.

\bibitem{DBLP:journals/ol/Schaefer09}
Andrew~J. Schaefer.
\newblock Inverse integer programming.
\newblock {\em Optim. Lett.}, 3(4):483--489, 2009.
\newblock URL: \url{https://doi.org/10.1007/s11590-009-0131-z}, \href
  {https://doi.org/10.1007/S11590-009-0131-Z}
  {\path{doi:10.1007/S11590-009-0131-Z}}.

\bibitem{schaefer2002completeness}
Marcus Schaefer and Christopher Umans.
\newblock Completeness in the polynomial-time hierarchy: A compendium.
\newblock {\em SIGACT news}, 33(3):32--49, 2002.

\bibitem{DBLP:journals/tcs/Stockmeyer76}
Larry~J. Stockmeyer.
\newblock The polynomial-time hierarchy.
\newblock {\em Theor. Comput. Sci.}, 3(1):1--22, 1976.
\newblock \href {https://doi.org/10.1016/0304-3975(76)90061-X}
  {\path{doi:10.1016/0304-3975(76)90061-X}}.

\bibitem{tsung1997optimal}
Lai Tsung-Chyan, Yu~N Sotskov, N~Yu Sotskova, and F~Werner.
\newblock Optimal makespan scheduling with given bounds of processing times.
\newblock {\em Mathematical and Computer Modelling}, 26(3):67--86, 1997.

\bibitem{DBLP:journals/orl/Wang09}
Lizhi Wang.
\newblock Cutting plane algorithms for the inverse mixed integer linear
  programming problem.
\newblock {\em Oper. Res. Lett.}, 37(2):114--116, 2009.
\newblock URL: \url{https://doi.org/10.1016/j.orl.2008.12.001}, \href
  {https://doi.org/10.1016/J.ORL.2008.12.001}
  {\path{doi:10.1016/J.ORL.2008.12.001}}.

\bibitem{DBLP:journals/4or/Woeginger21}
Gerhard~J. Woeginger.
\newblock The trouble with the second quantifier.
\newblock {\em 4OR}, 19(2):157--181, 2021.
\newblock URL: \url{https://doi.org/10.1007/s10288-021-00477-y}, \href
  {https://doi.org/10.1007/S10288-021-00477-Y}
  {\path{doi:10.1007/S10288-021-00477-Y}}.

\bibitem{DBLP:journals/tcs/Wrathall76}
Celia Wrathall.
\newblock Complete sets and the polynomial-time hierarchy.
\newblock {\em Theor. Comput. Sci.}, 3(1):23--33, 1976.
\newblock \href {https://doi.org/10.1016/0304-3975(76)90062-1}
  {\path{doi:10.1016/0304-3975(76)90062-1}}.

\bibitem{yang1999two}
C~Yang and J~Zhang.
\newblock Two general methods for inverse optimization problems.
\newblock {\em Applied Mathematics Letters}, 12(2):69--72, 1999.

\bibitem{DBLP:journals/rairo/Yang01}
Xiaoguang Yang.
\newblock Complexity of partial inverse assignment problem and partial inverse
  cut problem.
\newblock {\em {RAIRO} Oper. Res.}, 35(1):117--126, 2001.
\newblock URL: \url{https://doi.org/10.1051/ro:2001106}, \href
  {https://doi.org/10.1051/RO:2001106} {\path{doi:10.1051/RO:2001106}}.

\bibitem{DBLP:journals/coap/YangZ07}
Xiaoguang Yang and Jianzhong Zhang.
\newblock Inverse sorting problem by minimizing the total weighted number of
  changes and partial inverse sorting problems.
\newblock {\em Comput. Optim. Appl.}, 36(1):55--66, 2007.
\newblock URL: \url{https://doi.org/10.1007/s10589-006-0394-6}, \href
  {https://doi.org/10.1007/S10589-006-0394-6}
  {\path{doi:10.1007/S10589-006-0394-6}}.

\bibitem{DBLP:journals/orl/YangZ07}
Xiaoguang Yang and Jianzhong Zhang.
\newblock Partial inverse assignment problems under l\({}_{\mbox{1}}\) norm.
\newblock {\em Oper. Res. Lett.}, 35(1):23--28, 2007.
\newblock URL: \url{https://doi.org/10.1016/j.orl.2005.12.003}, \href
  {https://doi.org/10.1016/J.ORL.2005.12.003}
  {\path{doi:10.1016/J.ORL.2005.12.003}}.

\end{thebibliography}

\end{document}